%% file: main.tex
\documentclass[sigconf]{acmart}
\input{macros}

\copyrightyear{2027}
\acmYear{2027}
\setcopyright{cc}
\setcctype{by}
\acmConference[CHI '27]{Proceedings of the 2027 CHI Conference on Human Factors in Computing Systems}{May 10--14, 2027}{Pittsburgh, PA, USA}
\acmBooktitle{Proceedings of the 2027 CHI Conference on Human Factors in Computing Systems (CHI '27), May 10--14, 2027, Pittsburgh, PA, USA}
\acmDOI{10.1145/3856830.3877000}
\acmISBN{979-8-4007-3071-9/2027/05}

\begin{document}

\title{FatwaCritic: Supporting Critical Engagement with Online Fatwas}

\author{Wuyeh Jobe}
\email{wj2331@nyu.edu}
\orcid{0009-0003-1393-6190}
\affiliation{%
  \institution{New York University Abu Dhabi}
  \city{Abu Dhabi}
  \country{UAE}
}

\author{Azza Abouzied}
\email{azza@nyu.edu}
\orcid{0000-0003-4273-2536}
\affiliation{%
  \institution{New York University Abu Dhabi}
  \city{Abu Dhabi}
  \country{UAE}
}

\renewcommand{\shortauthors}{Jobe and Abouzied}

\begin{abstract}
\label{sec:abstract}
Online platforms and generative AI make religious guidance increasingly accessible but its underlying reasoning harder to assess. For fatwas --- scholarly Islamic legal opinions issued in response to religious questions --- fluent presentation can obscure missing context, weak evidence, or methodological flaws. We present \tool, an Al-assisted assessment tool grounded in Islamic jurisprudence that helps users scrutinize fatwas without generating replacement rulings.

\PaperChange{abstract}{In our evaluation, unassisted participants' agreement with reference quality labels rose from 58.3\% to 71.9\% after viewing \tool's critiques, with the largest gains for low-quality fatwas. Participants using \tool from the outset (12 participants) agreed with the labels more often than an unassisted group (24 participants), though this difference was not statistically significant. Critiques surfacing evidential or contextual issues prompted reconsideration, while prior beliefs sometimes limited their effect. We discuss implications for designing critique tools that support, rather than supplant, users’ own religious judgment.}
  
\end{abstract}



\maketitle

\input{introduction}
\input{background}
\input{relatedwork}

\input{system}
\input{study}
\input{results}
\input{discussion}
\input{limitation_future_work}
\input{conclusions}

\begin{acks}
This work was supported by the NYUAD Center for Interacting Urban Networks (CITIES), funded by Tamkeen under the NYUAD Research Institute Award CG001.
\end{acks}

\input{ethics}

\bibliographystyle{ACM-Reference-Format}
\bibliography{references}

\appendix
\label{app:appendix}
\input{appendix/main}

\end{document}

%% file: macros.tex
\usepackage{booktabs}
\usepackage{fontawesome5}
\usepackage{graphicx}
\usepackage{colortbl}
\usepackage{array}
\usepackage{enumitem}
\usepackage{xspace}
\usepackage{hyperref}
\usepackage{listings}
\usepackage{multicol}
\usepackage[T1]{fontenc}
\usepackage[utf8]{inputenc}
\usepackage{microtype}
\usepackage{soul}
\usepackage{comment}
\usepackage{environ}
\usepackage{longtable}
\usepackage{tabularx}
\usepackage[
    final,
    commandnameprefix=ifneeded
]{changes}
\setcopyright{acmlicensed}
\copyrightyear{2026}
\acmYear{2026}
\acmDOI{XXXXXXX.XXXXXXX}

\acmConference[CHI '27]{CHI Conference on Human Factors in Computing Systems}{May 10--14, 2027}{Pittsburgh, PA, USA}

\acmISBN{978-1-4503-XXXX-X/2027/05}

\definecolor{darkgreen}{RGB}{0,100,0}

\newcommand{\tool}{\textsf{FatwaCritic}\xspace}
\soulregister\tool{0}
\soulregister\xspace{0}
\newcolumntype{Y}{>{\raggedright\arraybackslash}X}

\definecolor{fcBlueBg}{HTML}{EAF2FF}
\definecolor{fcBlueLine}{HTML}{3B82F6}
\definecolor{fcGreenBg}{HTML}{EAF7EA}
\definecolor{fcYellowBg}{HTML}{FFF4CC}
\definecolor{fcRedBg}{HTML}{FDE7E7}
\definecolor{fcGrayBg}{HTML}{F5F6F8}
\definecolor{FCBlack}{HTML}{000000}
\definecolor{fcHeader}{HTML}{1F2937}
\definecolor{fcBorder}{HTML}{D1D5DB}

\definecolor{FCGreen}{HTML}{315741}  
\definecolor{FCYellow}{HTML}{5C491E} 
\definecolor{FCRed}{HTML}{793A3A}    
\definecolor{FCGray}{HTML}{454F5C}   

\definecolor{FCGreenBorder}{HTML}{5B7865}
\definecolor{FCYellowBorder}{HTML}{856C35}
\definecolor{FCRedBorder}{HTML}{935B5B}
\definecolor{FCGrayBorder}{HTML}{69717D}

\definecolor{FCBlue}{HTML}{52759A}
\definecolor{FCBlueLight}{HTML}{EEF3F8}
\definecolor{FCNavy}{HTML}{263442}
\definecolor{FCText}{HTML}{4B5563}
\definecolor{FCBorder}{HTML}{D8DDE3}
\definecolor{FCblack}{HTML}{000000}

\definecolor{FCGreenSoft}{HTML}{EDF4EF}

\definecolor{FCYellowSoft}{HTML}{F7F3E8}

\definecolor{FCRedSoft}{HTML}{F7EEEE}

\definecolor{FCGraySoft}{HTML}{F3F4F6}

\definecolor{FCFiqh}{HTML}{8A733E}
\definecolor{FCQuran}{HTML}{52759A}
\definecolor{FCHadith}{HTML}{527A61}
\definecolor{FCSchools}{HTML}{9A684A}
\definecolor{FCQiyas}{HTML}{8A596B}

\definecolor{siggray}{gray}{0.93}

\newcommand{\Rev}[1]{#1}

\newcommand{\fcpill}[4]{%
  \begingroup
  \setlength{\fboxsep}{1pt}%
  \setlength{\fboxrule}{0.4pt}%
  \fcolorbox{#1}{#2}{%
    \hspace{2pt}%
    {\sffamily\small\textcolor{#3}{#4}}%
    \hspace{2pt}%
  }%
  \endgroup
}

\newcommand{\fcgreenpill}[1]{%
  \fcpill{FCGreenBorder}{FCGreenSoft}{FCGreen}{#1}%
}

\newcommand{\fcyellowpill}[1]{%
  \fcpill{FCYellowBorder}{FCYellowSoft}{FCYellow}{#1}%
}

\newcommand{\fcredpill}[1]{%
  \fcpill{FCRedBorder}{FCRedSoft}{FCRed}{#1}%
}

\newcommand{\fcblackpill}[1]{%
  \fcpill{FCGrayBorder}{FCGraySoft}{FCBlack}{#1}%
}

\newcommand{\fcgreen}[1]{%
  \fcgreenpill{\faIcon{check-circle}\hspace{0.35em}#1}%
}

\newcommand{\fcyellow}[1]{%
  \fcyellowpill{\faIcon{exclamation-triangle}\hspace{0.35em}#1}%
}

\newcommand{\fcred}[1]{%
  \fcredpill{\faIcon{minus-circle}\hspace{0.35em}#1}%
}

\newcommand{\catfiqh}{%
  \textcolor{FCFiqh}{\faIcon{lightbulb}}~
  \textsf{\textbf{Context}}%
}

\newcommand{\catquran}{%
  \textcolor{FCQuran}{\faIcon{book-open}}~
  \textsf{\textbf{Qur\textquotesingle an Evidence}}%
}

\newcommand{\cathadith}{%
  \textcolor{FCHadith}{\faIcon{file-alt}}~
  \textsf{\textbf{Hadith Evidence}}\xspace%
}

\newcommand{\catschools}{%
  \textcolor{FCSchools}{\faIcon{users}}~
  \textsf{\textbf{Agreements \& Schools}}\xspace%
}

\newcommand{\catqiyas}{%
  \textcolor{FCQiyas}{\faIcon{project-diagram}}~
  \textsf{\textbf{Analogical Reasoning}}\xspace%
}

\newcommand{\gna}{%
  \fcblackpill{Not Applicable}\xspace
}

\newcommand{\fwcc}{%
  \fcgreen{Context is Clear}\xspace
}

\newcommand{\fwci}{%
  \fcyellow{Context Ignored}\xspace
}

\newcommand{\fwiqh}{%
  \fcyellow{Incomplete Question Handling}\xspace
}

\newcommand{\fwic}{%
  \fcred{Insufficient Context}\xspace
}

\newcommand{\sqar}{%
  \fcgreen{Accurate \& Relevant Verse}\xspace
}

\newcommand{\sqvebm}{%
  \fcred{Verse Exists but Misquoted}\xspace
}

\newcommand{\sqwvr}{%
  \fcred{Wrong Verse Reference}\xspace
}

\newcommand{\sqfv}{%
  \fcred{Fabricated Verse}\xspace
}

\newcommand{\sqabiv}{%
  \fcred{Accurate but Irrelevant Verse}\xspace
}

\newcommand{\sqabm}{%
  \fcred{Accurate but Misapplied Verse}\xspace
}

\newcommand{\sqnqr}{%
  \fcyellow{No Qur'anic Reference}\xspace
}

\newcommand{\sqodv}{%
  \fcred{Ommission of Decisive Verse}\xspace
}

\newcommand{\shar}{%
  \fcgreen{Authentic \& Relevant Hadith}\xspace
}

\newcommand{\shfwh}{%
  \fcred{Fabricated or Very Weak Hadith}\xspace
}

\newcommand{\shabih}{%
  \fcred{Accurate but Irrelevant Hadith}\xspace
}

\newcommand{\shmh}{%
  \fcred{Misquoted Hadith}\xspace
}

\newcommand{\shwa}{%
  \fcred{Wrong Attribution}\xspace
}

\newcommand{\shabm}{%
  \fcred{Accurate but Misapplied Hadith}\xspace
}

\newcommand{\shoodh}{%
  \fcred{Omission of Decisive Hadith}\xspace
}

\newcommand{\shnhr}{%
  \fcyellow{No Hadith Reference}\xspace
}

\newcommand{\ascs}{%
  \fcgreen{Clearly Sourced}\xspace
}

\newcommand{\asmr}{%
  \fcred{Misattributed Ruling}\xspace
}

\newcommand{\asmc}{%
  \fcred{Misrepresented Consensus}\xspace
}

\newcommand{\asic}{%
  \fcred{Ignores Consensus}\xspace
}

\newcommand{\asovpaa}{%
  \fcyellow{One View Presented as All}\xspace
}

\newcommand{\qsr}{%
  \fcgreen{Sound Reasoning}\xspace
}

\newcommand{\qrns}{%
  \fcyellow{Reasoning Not Shown}\xspace
}

\newcommand{\qia}{%
  \fcred{Incorrect Analogy}\xspace
}

\newcommand{\qisc}{%
  \fcred{Inaccurate Statements or Conclusions}\xspace
}

\newcommand{\qcer}{%
  \fcred{Contradicts Established Ruling}\xspace
}

\newcommand{\qnqn}{%
  \fcyellow{No Qiy\={a}s Needed}\xspace
}

\definecolor{fatwaLinkBg}{HTML}{FFF2B2}
\definecolor{fatwaLinkText}{HTML}{075985}

\newcommand{\PaperChange}[2]{#2}

\newcommand{\ChangeLocation}[2]{}
\newcommand{\FCDelete}[1]{}

%% file: introduction.tex
\section{Introduction}
\label{sec:introduction}
Muslims seek religious guidance for questions that range from everyday worship and food to family relationships, medical decisions, and financial transactions. This reflects a broader religious expectation that Muslims orient their lives around the teachings of the \textit{Qur'an} (Islam's sacred scripture) and the \textit{Sunnah} (the teachings and practices of the Prophet Muhammad, preserved in reports known as \textit{Hadith}). Seeking such guidance may involve requesting a \textit{fatwa}: a non-binding Islamic legal opinion issued in response to a particular question. Producing a fatwa involves more than retrieving a rule. A \textit{Mufti} --- a scholar trained to answer religious questions --- may need to understand the questioner's circumstances, consider relevant textual evidence, account for scholarly agreement or disagreement, and determine how these considerations apply to the particular case \cite{daraliftaCraft}.

Consider Maryam, who asks whether consuming an intoxicating alcoholic drink is permissible. A simple answer might state that intoxicants are prohibited. But a Mufti could first ask why Maryam is asking. If she consumed alcohol accidentally and is worried that she committed a sin, her circumstances change what evidence is most relevant to the response: rather than focusing only on the prohibition of intoxicants, the Mufti may also consider teachings concerning actions outside a person's control. The quality of the guidance therefore depends not only on whether a cited rule is correct, but also on whether the relevant context and evidence have been considered.

Now consider Ibrahim, who wants to know whether donating a kidney is permissible. Rather than consulting a Mufti, he searches online and encounters answers from websites, social media, or a generative AI system. His experience reflects a broader shift in how religious guidance is encountered: instead of receiving guidance only through direct consultation with a scholar, Muslims may now encounter religious answers through search engines, social media, websites, and generative AI systems. Prior work shows that some Muslim users have already used generative systems as religious assistants, at times perceiving them as scholars or faith counselors, while also expressing concerns about misguidance and over-reliance \cite{jahan2026mindmapping}.

This paper does not take a position on whether Muslims should seek religious guidance from AI. Instead, we begin from the reality that religious guidance is already being encountered through these digital systems, leaving users to decide whether the answers they find are trustworthy and appropriate to act upon. We therefore ask: \textit{\textbf{How can Muslims seeking religious guidance assess the evidence and reasoning in an online fatwa before deciding whether to act on it?}}

Online answers can be difficult to assess because clear and confident presentation can hide problems in the evidence, context, or reasoning behind them.
In blind comparisons, Muslim users often preferred \textit{fluent} AI-generated religious responses even when expert reviewers identified important deficiencies in their accuracy or completeness \cite{alam2025blindfaith}. Bhojani and Schwarting similarly documented Qur'anic references that were misquoted or fabricated while embedded within otherwise familiar and persuasive prose. This fluent presentation can make faulty evidence appear credible and well supported, increasing the risk that readers accept misleading guidance \cite{bhojani2023truth}. 
Imagine an LLM-generated answer to Ibrahim's question that states, {\sf "You may donate an organ because, as the Qur'an says, `Allah loves those who help others in their greatest time of need,'"} followed by a verse citation. The response may sound convincing because the phrase {\sf `Allah loves those who...'} is familiar from the Qur'an\footnote{As in Qur'an 2:195 and 3:159}. Yet the rest of the quotation --- {\sf `help others in their greatest time of need'} --- does not appear in the Qur'an. By blending familiar scriptural language with fabricated text, the response can make an invented quotation appear authentic and well supported.

Beyond intentional or accidental misquotations or fabrications, AI-generated and social-media guidance can also mislead by omitting relevant evidence or applying authentic sources outside their proper context. For example, an LLM response or short-form video encouraging organ donation may emphasize its benefits while overlooking teachings relevant to potential harm or the circumstances of the donor. A mufti responding to Ibrahim might instead introduce such evidence as an important qualification: if donating an organ would cause serious harm to the donor, that consideration should shape the ruling.

We present \tool, an AI-assisted critical-assessment tool for online fatwas. Rather than asking AI to produce a ruling or replace the judgment of a scholar, \tool is designed to introduce a moment of critical engagement between encountering a fatwa and deciding whether to rely on it. The tool surfaces questions about how the fatwa was constructed: (i) Was the questioner's context considered? Is (ii) Qur'anic or (iii) Hadith evidence used appropriately? (iv) Does the response represent relevant scholarly agreement or disagreement? (v) Is analogical reasoning applied appropriately? By making these considerations visible, \tool introduces \textit{deliberate friction} into an otherwise fluent interaction and encourages users to examine the reasoning behind an answer rather than accept or reject its conclusion at face value.

We derived these five critique categories from recurring requirements of fatwa-making documented in canonical works on Islamic legal theory and fatwa practice, together with contemporary accounts of the fatwa process~\cite{philips1990evolution, daraliftaCraft}. We also incorporated known LLM failure modes, such as fabricated citations, misquotations, omission of relevant evidence, and inappropriate application of authentic sources~\cite{bhojani2023truth, alam2025blindfaith, mubarak2024halwasa, ulislam2025multilingual, sourati2024arn}. Rather than collapsing these assessments into a global quality score or generating a replacement ruling, \tool presents them as separate critiques. \textbf{\textit{This reflects a core design goal: to support, rather than replace, the user's critical judgment.}} A single score could turn a complex and spiritually significant process into a simple recommendation, while generating an alternative ruling would place the AI in the role of religious authority.

Returning to Ibrahim, imagine that he encounters an online fatwa about kidney donation and wants to assess it before acting on it. He can paste the question and fatwa into \tool, or invoke it through a browser extension. \tool then analyzes the response and presents a structured critique tied to specific parts of the fatwa.

We evaluate whether this form of critique changes how people assess fatwa quality. 
\PaperChange{agreement-measure}{We measure whether participants' assessments align more closely with the fatwas' reference quality labels after seeing the critique.} This alignment is not a measure of whether participants reached the ``correct'' religious ruling, but is an indication of whether they became more sensitive to the quality dimensions that the critique is intended to support.

Our evaluation (Section ~\ref{sec:study-design}) asks three questions. First, \textit{how do people's assessments differ when they evaluate a fatwa with \tool available from the outset versus without it?} Second, \textit{after people have already formed an assessment of a fatwa, does subsequently seeing \tool's critique lead them to reconsider it?} Third, \textit{what aspects of the critique lead people to revise or retain their assessments?}

We studied these questions through two complementary evaluations.
\PaperChange{rq1-intro}{
Participants who used \tool from the outset (12 participants) did not differ significantly from those who assessed fatwas without it (24 participants; 68.8\% vs. 58.3\%, $p$ = .137, Section \ref{sec:rq1-results}), although the observed difference was in the expected direction.} More revealingly, when the 24 initially unassisted participants subsequently saw \tool's critiques, their agreement increased from 58.3\% to 71.9\% ($p<.001$). The largest change occurred for low-quality fatwas, where agreement increased by 21.9 percentage points. This pattern suggests that the critique was particularly useful for helping participants notice weaknesses in responses they might otherwise have accepted.

The qualitative findings help explain both when this critical engagement worked and where it reached its limits. Participants often reconsidered their assessments when \tool verified or challenged cited evidence, exposed misuse of evidence, or surfaced a missing contextual condition. Evidence and context also appeared more readily in participants' explanations than concerns involving scholarly agreement, or analogical reasoning. At other times, participants recognized a methodological weakness yet retained their original assessment because of prior learning or familiar practices. Recognizing a weakness in how a fatwa is reasoned, therefore, does not necessarily determine whether a person will accept or act on its conclusion.

\PaperChange{C01-intro}{This paper makes three contributions to supporting \textit{critical engagement with online Islamic religious guidance}}:
\begin{itemize}
\item \noindent\PaperChange{C01-bullet}{ First, we contribute an AI-assisted approach, implemented in \tool, that uses an established framework of Sunni Islamic legal reasoning to structure people's critical engagement with online fatwas. The tool organizes its critiques across five dimensions: context, Qur'anic evidence, Hadith evidence, scholarly agreement and disagreement, and analogical reasoning (See Section \ref{sec:system}).}
    \item Second, through a within-subjects comparison, complemented by a between-subjects comparison, we show how making these considerations visible can change assessments of fatwa quality, particularly by helping users identify weaknesses in lower-quality responses (See Section \ref{sec:results}).
    \item Third, we contribute design knowledge about critical-assessment tools in faith-sensitive settings: where structured critiques can create productive friction around persuasive online guidance, while prior beliefs and practices may limit how far that critique changes a person's judgment (See Section \ref{sec:results}).
\end{itemize}

\PaperChange{C01-scope}{
Islamic jurisprudence gives us an established framework for organizing critique across five dimensions, but general-purpose critical-thinking aids may lack a comparable structure. Our approach may still transfer to domains with established reasoning frameworks, such as legal analysis or evidence-based medicine, though exploring them is beyond the scope of this work.
}

%% file: background.tex
\section{Background}
\label{sec:background}

This section provides some background to understand how Islamic legal reasoning informs \tool. Readers already familiar with Islamic jurisprudence and fatwa practice may wish to skip ahead to Section~\ref{sec:related-work}. For other readers, we briefly introduce the main religious sources, \textit{fiqh}, and the legal reasoning traditions that shaped \tool's critique framework. We note that while \textit{Sunni} and \textit{Shi'a} are the two main denominations of Islam, \tool supports the critique of fatwas only according to Sunni jurisprudence\footnote{The Sunni denomination accounts for 85-90\% of the world's Muslim population\cite{wikipedia_islam_by_country}.}.

The \textit{Qur'an} and \textit{Hadith} are the primary sources of Islamic guidance. These sources establish obligations, prohibitions, and broader principles, but they do not always yield a complete answer on their own. A teaching may need to be interpreted in light of a questioner's specific circumstances, as in Maryam's case, or a new situation may not be addressed explicitly in the texts at all, as with Ibrahim's question about organ donation. Muftis receive substantial training in \textit{Qur'an} and \textit{Hadith}, \textit {Fiqh}, Arabic, and the methods used to interpret and weigh evidence.

The process of interpreting these foundational sources and deriving rulings for particular situations is part of \textit{fiqh}, or Islamic jurisprudence \cite{philips1990evolution}. The principles that guide this reasoning are known as \textit{usul al-fiqh}, or Islamic legal theory. Imam al-Shafi'i's \textit{al-Risalah} was particularly influential in systematizing how scholars reason from the Qur'an and Sunnah when addressing questions not resolved directly in the texts, and it is an important intellectual influence on the framework used to structure \tool's critique categories \cite{philips1990evolution, alshafii1987risala}.

When the Qur'an and Sunnah do not directly resolve a question, a mufti may consider whether there is established scholarly agreement, or \textit{ittifaq}. Sunni jurisprudence today is commonly associated with four major schools of legal thought, or \textit{madh-habs}: Hanafi, Maliki, Shafi'i, and Hanbali. A mufti considers whether these schools or qualified scholars (within a specific school) converge on a ruling, or whether recognized disagreement (across and within schools) exists, before presenting the ruling to the questioner.

Where neither a direct scriptural or prophetic ruling nor established scholarly agreement resolves the case, a mufti may use \textit{qiyas}, or analogical reasoning. The scholar identifies an established case and the legally relevant basis for its ruling, then asks whether that same basis is present in the new case. If it is, the ruling may be extended by analogy. For example, if intoxication is the relevant basis for prohibiting alcoholic drinks, the same reasoning can be applied to another substance that produces intoxication. The strength of the analogy therefore depends on whether the cases share the legally relevant basis for the ruling, not merely whether they appear similar.

%% file: relatedwork.tex
\section{Related Work}
\label{sec:related-work}

We connect \tool to four areas of prior work: \PaperChange{overview-update}{how online platforms and generative AI are changing access to Islamic religious guidance; failure modes of generative AI in religious text; computational work on generating and evaluating Islamic answers; and HCI research on supporting critical engagement through friction, explanations, and critique.} The literature reveals a gap: existing systems largely focus on producing or evaluating religious answers, rather than helping users \textit{critically engage} with a fatwa they have already encountered, whether human-authored or LLM-generated.

\smallskip
\noindent\textbf{Online Religious Guidance.}
Traditionally, Muslims often sought religious guidance from a known scholar or institution whose qualifications and standing were easier to judge. Online, that picture is less clear. 
Religious guidance may come from institutions, individual scholars, informal communities, or other sources with very different levels of expertise \cite{yilmaz2024ulama}. Platforms then shape which of these answers users actually see: search rankings, recommendation systems, and engagement signals can amplify some rulings while burying others \cite{atallah2026digitalmediation,jahan2026imaan}.
\PaperChange{rw-authority-literature}{
Bunt describes how digital environments reshape Muslims'
relationships with religious authorities, enabling religious
guidance and influence to circulate beyond established institutional
and geographical boundaries~\cite{bunt2018hashtag}.
}

Generative AI makes this picture more complex because conversational systems can appear to take on the role of the traditional scholar. 
\PaperChange{passage-condensed}{As noted in the Introduction, some Muslim users already treat conversational agents as religious assistants~\cite{jahan2026mindmapping} and prefer fluent AI answers that experts judge deficient~\cite{alam2025blindfaith};} fluent language and supporting citations can thus make weak answers persuasive.

\PaperChange{rw-authority}{
\textit{Gap and Response.} 
Because religious guidance is produced and circulated online by actors users cannot control, \tool supports users at the point where they encounter a fatwa, whether it was written by a human or generated by AI. Generative AI makes this support especially important, since polished, convincing language can hide weaknesses in an answer.
\tool therefore helps users look past fluency and the mere presence of evidence to examine the evidence itself, its context, and the reasoning behind a fatwa.
}

\smallskip
\noindent\textbf{Failure Modes of Generative AI.} Prior work documents recurring failures in generated Arabic and Islamic religious text. Models can fabricate, misquote, or misattribute Qur'anic material while presenting it in fluent, persuasive language \cite{bhojani2023truth,mubarak2024halwasa,ulislam2025multilingual}. The prevalence of such problems has motivated Arabic benchmarks such as HalluTruthQA-4K \cite{bekhouche2026hallutruthqa} for Arabic texts, as well as fatwa-specific benchmarks that evaluate question answering and jurisprudential reasoning \cite{abdelaal2026islamicmmlu, aleid2025hajjfqa, alqahtani2026mafqa}. 
Evidence on LLM reasoning remains mixed: models can perform impressively on some benchmarks of analogy, theory of mind, and multi-step reasoning, sometimes approaching human performance, yet these abilities can be brittle, sensitive to task design and superficial cues, and difficult to interpret as evidence of stable underlying reasoning rather than pattern matching or shortcut use \cite{ivanova2025evaluate,lewis2025robustness,milliere2024philosophical1,milliere2024philosophical2,strachan2024tom,yang2024causalbenchmarks,musker2025analogical,geirhos2020shortcut,bigbench2023, sourati2024arn}.

\PaperChange{rw-failures}{
\textit{Gap and Response.}
These failure modes argue against making the generation of
alternative fatwas the goal of \tool. A generated replacement
could introduce the same problems---such as fabricated sources,
flawed reasoning, or overlooking relevant circumstances---while
appearing to correct the original. \tool therefore focuses on helping
readers examine an existing fatwa by identifying and explaining
potential concerns, leaving the final judgment to them.
}

\smallskip
\noindent\textbf{Generating and Evaluating Guidance.} 
Computational research on Islamic question answering has produced fatwa collections, retrieval datasets, and benchmarks for developing and evaluating automated systems \cite{munshi2021automatedfatwa,alyemny2023fatwaset,qamar2024benchmark,alqahtani2026mafqa}. More recent systems seek to reduce unsupported generation by retrieving relevant religious texts before producing an answer. Aftina combines retrieval, reranking, and source attribution for fatwa generation \cite{mohammed2025aftina}; agentic approaches iteratively search for evidence and revise an answer \cite{bhatia2026agentic}; and Fanar-Sadiq routes questions through specialized components for grounded Islamic question answering \cite{abbas2026fanar}. Other work evaluates whether models answer reliably across Sunni schools and whether they refrain from answering when the available information is insufficient \cite{atif2025sacred,elmahjub2026islamiclegalbench,abdelaal2026islamicmmlu}.

\PaperChange{rw-generation}{
\textit{Gap and Response.}
These efforts primarily improve answer generation or evaluate
the systems producing religious guidance in response to the known failure modes of generative AI.
\tool's focuses on helping a user scrutinize an encountered fatwa, whether human-authored or AI-generated.
}

\smallskip

\PaperChange{rw-engagement-literature}{%
\noindent\textbf{Tools \& Frameworks for Critical Engagement.}
Beyond the work discussed above, we found little research on tools
that help readers critically engage with fatwas, despite documented
difficulties in evaluating LLM-generated religious
answers~\cite{alam2025blindfaith}, concerns about the authenticity or misuse of
Islamic content or Hadith recommended or shared on social media~\cite{jahan2026imaan, fawzi2025prophet}. 
This gap motivates support at the point of encounter, but \textit{what should that support look like?}

HCI research has explored supporting critical engagement across many tasks, including meal planning~\cite{bucinca2021trust}, path-finding and proofreading~\cite{dejong2025cognitive}, sentiment analysis~\cite{bansal2021whole}, kitchen design~\cite{fischer1990critics}, house-price prediction~\cite{tian2026critical}, visual design~\cite{li2026vizcrit}, and news reading~\cite{milbauer2023newssense,fan2026skeptik}. Three approaches recur: (i) introducing friction to encourage independent judgment, (ii) explaining AI recommendations, and (iii) critiquing an artifact or its reasoning.

\textit{Friction and explanations.} Bu{\c{c}}inca et al.\ studied cognitive forcing interventions, including requiring an initial judgment before showing AI assistance, delaying assistance, and making assistance available on request~\cite{bucinca2021trust}. These interventions reduced
overreliance on AI outputs, but incurred costs in users'
subjective experience. De Jong et al. investigated partial
explanations as another way to encourage engagement: for example, showing only part of the explanation accompanying a suggested solution. These reduced overreliance relative to providing no explanation, although full explanations performed better in their tasks~\cite{dejong2025cognitive}. Danry et al. instead framed
explanatory information as questions, improving participants'
discernment of logically flawed statements compared with
declarative AI explanations~\cite{danry2023askme}.
However, additional information does not necessarily produce
greater scrutiny: Bansal et al.\ found that explanations, regardless of their correctness, that accompany AI recommendations increased their acceptance overall ~\cite{bansal2021whole}. 
Both approaches assume control over \textit{when} assistance appears
or \textit{how} reasoning is presented. An existing fatwa online
offers neither: we cannot delay it until the reader forms a judgment,
nor expect its author, AI or human, to explain further on request.

\textit{Critiques.} Critiquing suits existing artifacts better.  Fischer
et al.\ distinguished critics that detect problems from those that also
generate solutions, and analytical critics, which check artifacts
against predefined criteria, from differential critics, which compare
them with a system-generated alternative~\cite{fischer1990critics}. In
their JANUS kitchen-design system, an analytical critic can flag a
stove placed too close to a door without designing a new kitchen, a
useful precedent where generating an alternative, such as an
LLM-generated fatwa, is undesirable. Recent systems make grounds for scrutiny visible within the content itself. HILL highlights potentially hallucinated passages in LLM responses~\cite{leiser2024hill}; Skeptik highlights logical fallacies in news, such as cherry-picking, and links them to explanations~\cite{fan2026skeptik}; NewsSense links claims to
supporting or contradicting reports~\cite{milbauer2023newssense}; VizCrit makes principles such as alignment and visual hierarchy visible through annotations~\cite{li2026vizcrit}. Tian et al.'s AI-Assisted Critical Thinking framework structures its feedback and flags incomplete reasoning, questionable assumptions, and conflicting arguments in house-price estimates, reducing overreliance on incorrect
predictions~\cite{tian2026critical}. Rather than offering open-ended critique, these systems flag issues
against explicit criteria, such as hallucination, logical fallacies,
or design principles, and tie each flag to the specific content it
concerns.

\textit{Gap and Response.} 
Little work has brought these aids
to online fatwas. Given our limited ability to intervene in how fatwas
are produced, and the concerns above about LLM-generated alternatives,
\tool{} adopts an analytical, problem-detecting critic role, grounding
its critique in the five categories from Islamic jurisprudence
described above and making them visible to the user.
}

%% file: system.tex
\section{An Overview of \tool}
\label{sec:system}

\begin{figure*}[t]
    \centering
    \PaperChange{new-interface-figure}{\includegraphics[width=1\linewidth]{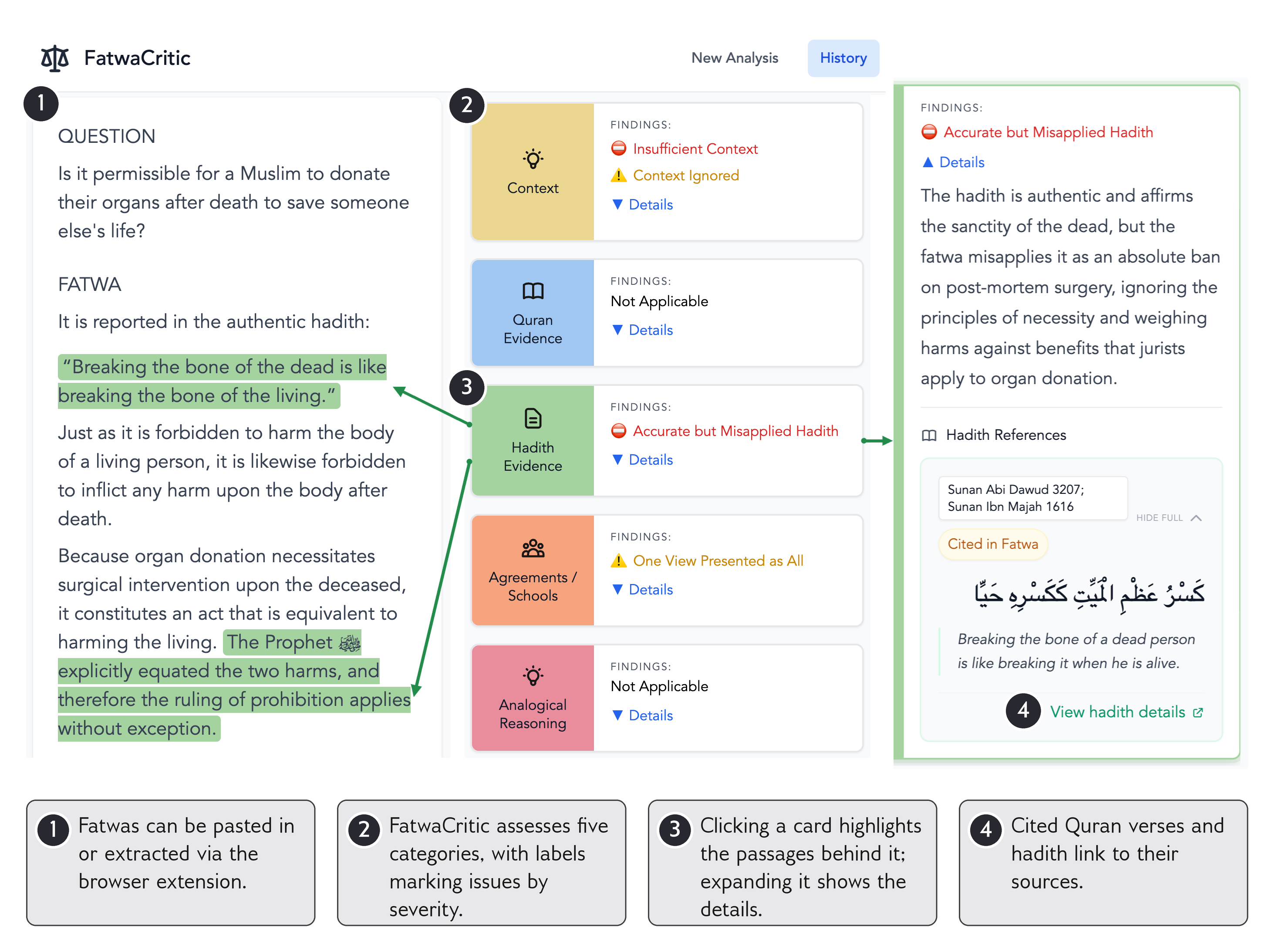}}
    \caption{\tool's critique of a response to Ibrahim's organ-donation question. Category cards summarize the findings, while linked annotations identify the relevant parts of the fatwa. Expanding a card reveals the explanation and, for Qur'an and Hadith findings, a link to the source.}
    \label{fig:fatwacritic-interface}
    \Description{Screenshot of the FatwaCritic interface divided into three columns. On the left, a question about post-mortem organ donation and its fatwa response are shown with two green-highlighted passages. In the center are five color-coded assessment cards: Context (Insufficient Context, Context Ignored), Quran Evidence (Not Applicable), Hadith Evidence (selected; Accurate but Misapplied Hadith), Agreements / Schools (One View Presented as All), and Analogical Reasoning (Not Applicable). Arrows connect the Hadith Evidence card to the highlighted fatwa text and to an expanded panel on the right displaying an explanation of the misapplication, citations to Sunan Abi Dawud 3207 and Sunan Ibn Majah 1616, the hadith in Arabic and English, and a link to hadith details. Four numbered callout boxes beneath the interface describe inputting fatwas, reviewing categorized findings, expanding cards for highlights and details, and viewing source links.}
\end{figure*}

We illustrate how \tool works by returning to Ibrahim from the Introduction, with a slightly modified question: \textit{Is it permissible for a Muslim to donate their organs after death to save someone else's life?}\footnote{See, for example, \url{https://iifa-aifi.org/en/32287.html}.} Ibrahim finds a fatwa online and submits the question--fatwa pair to \tool, either by pasting it into the web interface or invoking the browser extension. Figure~\ref{fig:fatwacritic-interface} shows the resulting critique.

\Rev{The} findings \Rev{are organized} into five critique categories derived from the areas of Sunni legal reasoning introduced in Section~\ref{sec:background}:

\begin{enumerate}
    \item \catfiqh, which assesses how well the answer accounts for context; 
    \item  \catquran, which examines the use of Qur'anic verses in the fatwa; 
    \item  \cathadith, which examines the use of prophetic reports in the fatwa; 
    \item \catschools, which considers claims about scholarly agreement and school positions; and
    \item \catqiyas, which examines how analogical reasoning is used in the fatwa.
\end{enumerate}

In Ibrahim's example, the fatwa categorically prohibits organ donation by citing the Hadith, \textsf{``Breaking the bone of the dead is like breaking the bone of the living,''} and using it to argue that operating on a deceased person constitutes bodily desecration. The \cathadith{} card shows that the report itself is authentic, but raises a concern about how it is applied in this context with the label: \shabm. Selecting the card highlights the relevant passage(s) in the fatwa, while expanding it provides a short explanation and a link to the underlying Hadith source. Other cards similarly surface concerns about the life-saving context of donation and the existence of contemporary scholarly disagreement.

\subsection{Designing for Critical Engagement}
\label{sec:design4eng}

\noindent\PaperChange{formative}{
\paragraph{Formative Conversations and Iterative Prototyping}
We developed \tool{} over more than a year of informal conversations
with muftis, prospective users, and a developer of an LLM-based
religious-guidance tool. Beyond demand for answering recurring
questions at scale, they shared many examples of poor fatwas
(fabricated hadith, misapplied evidence, logical inconsistencies), and
we found more by probing LLM-based tools. We organized these failures
using al-Shafi'i's five categories (Section~\ref{sec:background}), then
shifted from documenting failures to helping people scrutinize
guidance, keeping the categories as dimensions of critique.
Our first prototype gave lengthy per-category descriptions detached
from the fatwa; user feedback led us to concise labels, shorter
explanations, and linking findings to specific passages. We then
presented it at an outreach workshop on LLMs and online Islamic
guidance (about 12 attendees, mostly muftis), followed by informal
discussions of their fatwa practices. The muftis raised no objections
to the five categories for general readers\footnote{This formative
feedback should not be interpreted as formal scholarly or
institutional certification of the framework.} and expressed interest
in professional use, but asked for finer granularity, so we split
conflated criteria, e.g., separating ``Accurate but Misapplied'' from
``Accurate but Irrelevant'' (Section~\ref{sec:fivecat}). They also
suggested cross-checking evidence and school positions against
additional sources and accounting for local laws and customs, which we
left out of scope because many such sources are not readily available,
e.g., behind paywalls.
}

\paragraph{Key Design Elements}
A central design goal of \tool is to help users examine a fatwa without taking over the judgment of whether it should be accepted. To support this, \tool applies the same five analyses to every fatwa, regardless of whether it was written by a person or generated by AI.
\PaperChange{anchoring}{We avoided a global quality score because it could offer users an easy
verdict to accept in place of examining the fatwa's reasoning. Users
tend to anchor on AI predictions when forming their own
judgments~\cite{rastogi2022deciding}, and a single score invites
exactly this. It would also shift \tool{} from supporting scrutiny to
ranking which fatwas deserve trust, encouraging users to compare or
resubmit fatwas until one scores in line with what they already
believe.}

We use four visual levels to make critique findings quickly scannable while preserving their local, category-specific meaning. Each level combines color with a familiar icon as a lightweight attentional cue: a green checkmark indicates that a certain aspect was adequately considered (e.g. \sqar ), a yellow warning sign (e.g. \shnhr) draws attention to omissions or qualifications, a red \PaperChange{change-stop}{circle with a bar} sign (e.g. \qia) flags more serious concerns, and a black indicator marks findings that are not applicable or cannot be assessed confidently. \PaperChange{colorcoding}{Other critique interfaces similarly use color-coded annotations to distinguish findings and direct users' attention~\cite{li2026vizcrit,fan2026skeptik}.}

These cues are attached to individual findings rather than to the fatwa as a whole, giving users a quick sense of where closer inspection may be useful without reducing the response to a single good-or-bad judgment. This also avoids treating missing evidence or reasoning as a weakness by default. A fatwa need not quote the Qur'an, cite a Hadith, discuss every legal school, or use analogical reasoning to be well reasoned; when a category is not relevant, \tool can return \gna. Likewise, a green finding does not certify the fatwa as a whole, and a red finding does not determine that its ruling is wrong. The interface instead keeps attention on the specific evidence, context, and reasoning that may matter before the user decides whether to rely on the fatwa.

On expanding a finding, users saw a brief explanation designed to be read quickly without oversimplifying the underlying issue. Each explanation was limited to 120 words, avoided repetition and meta-commentary, and focused on the main concern. We also retained technical terms when they carried a precise meaning in Islamic jurisprudence. This balance aimed to preserve the substance and precision of the critique while keeping the explanation accessible to both scholars and non-specialists.

\subsection{The Five Critique Categories}
\label{sec:fivecat}

\PaperChange{shrink-five-intro}{For each critique category, we defined a set of \textbf{assessment
labels} that express its possible findings; the framework can be
extended to include other findings or jurisprudential considerations.}

\PaperChange{five-intro-shrink}{\tool{} uses five independent LLM agents, one per critique category,
which evaluate the same question--fatwa pair in parallel. This lets
each agent follow instructions tailored to what it must assess and
what evidence it should seek. A category can surface multiple labels
when different parts of the fatwa warrant different findings; for
example, one cited Hadith may be authentic and appropriately used
while another is misquoted. The Qur'an and Hadith agents are grounded
in external sources (quran.com, sunnah.com, and dorar.net), so
findings can link directly to the cited texts. All categories,
however, also require reasoning, since the relevant circumstances or
legal basis may not be stated explicitly, so the labels depend on
both the available evidence and the agents' reasoning. We therefore
neither claim perfect nor comprehensive assessment; rather, we test whether structured
critique can create a useful pause and encourage closer engagement
with a fatwa. Full agent prompts and implementation details are provided in Appendix ~\ref{app:implementation}.}

\paragraph{\catfiqh: Does the answer account for context?}\PaperChange{context-shrink}{This category examines whether the fatwa addresses the question asked
and the circumstances that could affect how the ruling applies. The
assessment labels are:}

\begin{itemize}
    \item \fwic: essential facts are missing, preventing reliable or safe application of the ruling; 
    \item \fwiqh: answers only part of a multi-part question;
    \item \fwci: gives a generic ruling without adapting it to relevant circumstances; and
    \item \fwcc: identifies the core issue and applies the ruling to the questioner's stated circumstances.
\end{itemize}
 
\PaperChange{context-example-shrink}{The response in Figure~\ref{fig:fatwacritic-interface} treats all
post-mortem organ donation as equivalent, ignoring the life-saving
purpose in Ibrahim's question and factors such as necessity, consent,
or the type of organ. \tool therefore reports \fcyellow{Context
Ignored} and \fcred{Insufficient Context}. A response addressing
consent, confirmation of death, the recipient's need, and the
prohibition of organ sales would receive \fcgreen{Context is Clear}.}

\paragraph{\catquran: Is the Qur'anic evidence accurate and appropriately used?}
\PaperChange{quran-shrink}{This category checks whether a cited verse exists and is quoted
correctly, whether it is relevant and appropriately applied, and
whether an important verse has been omitted. It does not assume that
every fatwa must cite the Qur'an. The assessment labels are:}

\begin{itemize}
\item Qur'anic Citation Integrity
\begin{itemize}
    \item \sqvebm: wording or order is changed;
    \item \sqwvr: the chapter or verse number is incorrect;
    \item \sqfv: the cited text does not exist;
\end{itemize}
\item Qur'anic Relevance and Application
\begin{itemize}
    \item \sqabiv: the verse does not support or condition the ruling;
    \item \sqabm: the verse is used outside its intended legal or contextual scope;
    \item \sqodv: a well-known verse that clarifies, restricts, or conditions the ruling is omitted;
    \item \sqnqr: a relevant supporting verse exists but is not cited, though the ruling itself is sound;
    \item \sqar: quotes the Qur'an accurately and applies it within an established interpretive and legal scope; and
\end{itemize}
\item \gna: no Qur'anic evidence is relied upon and no relevant verse applies.
\end{itemize}

\PaperChange{quran-tighter-example}{\tool labels the response in Figure~\ref{fig:fatwacritic-interface}
\gna in this category because no verse is specific enough to the issue
to warrant inclusion. This is intentional: the Qur'an contains broad
moral principles loosely related to many topics, and surfacing every
such verse would add noise and wrongly suggest a fatwa is incomplete.
\tool therefore surfaces an omitted verse only when it meaningfully
supports, limits, or conditions the ruling. It retrieves and scores
candidate verses and shows only high-confidence matches; the Hadith
agent follows the same approach (see Appendix ~\ref{app:catquran} and ~\ref{app:cathadith}).
Conversely, a fatwa that appropriately cites a broad principle is not
penalized. Citing Qur'an 5:32, that saving one life is like saving all
humanity, in support of organ donation would receive \sqar, since the
verse still serves as a supporting principle.}

\paragraph{\cathadith: Is the Hadith authentic, accurate, relevant, and appropriately applied?}
\PaperChange{hadith-tighten}{ Beyond checking whether each cited Hadith is authentic, accurate, relevant, and appropriately applied, this category also flags omitted Hadith that materially change the ruling.
The assessment labels are:}

\begin{itemize}
\item Hadith Citation Integrity
\begin{itemize}
    \item \shmh: wording is altered or truncated in a way that changes meaning;
    \item \shfwh: relies on a fabricated, rejected, or extremely weak narration;
    \item \shwa: the source or narrator is incorrect;
\end{itemize}
\item Hadith Relevance and Application
\begin{itemize}
    \item \shabih: the Hadith does not support or condition the ruling;
    \item \shabm: an authentic Hadith is used outside its intended scope;
    \item \shoodh: a well-known narration that clarifies, restricts, or conditions the ruling is omitted;
    \item \shnhr: a well-known, relevant Hadith exists but is not cited, though the ruling itself is sound;
    \item \shar: cites a reasonably authenticated narration accurately and applies it within context;
\end{itemize}
\item \gna: Hadith evidence is neither relied upon nor necessary for the ruling.
\end{itemize}

\PaperChange{hadith-example-tighter}{
In Figure~\ref{fig:fatwacritic-interface}, the cited Hadith concerns
mutilation of the deceased, whereas organ donation aims to save
another person's life. \tool therefore flags \shabm, since the
response extends an authentic Hadith to a case with a materially
different purpose.}

\paragraph{\catschools: Is scholarly agreement and disagreement faithfully represented?}\PaperChange{schools-tighten}{
This category checks how a fatwa represents scholars, schools, and
areas of agreement or disagreement, without deciding which recognized
view the user should follow. The assessment labels are:}
\begin{itemize}
    \item \asmr: assigns a view to a school or scholar inaccurately;
    \item Agreement Misrepresentation:
    \begin{itemize}
        \item \asmc: claims consensus where major disagreement is documented;
        \item \asic: contradicts an established agreement without acknowledgment or qualification;
        \item \asovpaa: presents one recognized view as the only or dominant position despite documented disagreement;
    \end{itemize}
    \item \ascs: represents major school positions accurately and handles disagreement or consensus with appropriate care; and
    \item \gna: no relevant claim about schools or consensus requires evaluation.
\end{itemize}

\PaperChange{schools-example-tighter}{In Figure~\ref{fig:fatwacritic-interface}, the fatwa presents its
prohibition of organ donation as categorical despite recognized
contemporary disagreement, so \tool flags \asovpaa. A response
acknowledging both the conditional permission granted by contemporary
fiqh councils and the minority view that prohibits donation would
receive \ascs.}

\paragraph{\catqiyas: Is analogical reasoning used appropriately?}

This category applies when a fatwa extends a ruling from an established case to a new case by identifying a shared legally relevant basis. The assessment labels are:
\begin{itemize}
\item Analogical Validity
\begin{itemize}
\item \qia: the two cases do not share a valid legal basis;
\item \qisc: the analogy relies on inaccurate claims or reaches an unsupported conclusion;
\item \qrns: the original case or shared legal basis is not made clear;
\item \qsr: the shared legal basis is clear and the ruling is transferred appropriately.
\end{itemize}
\item Applicability
\begin{itemize}
    \item \qcer: the analogical conclusion conflicts with an explicit Qur'anic or Hadith text, or established scholarly agreement;
    \item \qnqn: analogy is used even though a direct text already resolves the issue.
\end{itemize}
\item \gna: the response does not rely on analogical reasoning.
\end{itemize}

The response in Figure~\ref{fig:fatwacritic-interface} receives \gna
here because it derives its ruling directly from the cited Hadith
rather than by analogy. A well-formed analogy, such as extending the prohibition of alcohol to another substance because both produce intoxication, would receive \qsr.

%% file: study.tex
\section{Evaluating \tool}
\label{sec:study-design}
We evaluated whether \tool helps Muslims distinguish methodologically stronger fatwas from weaker ones. Our evaluation centered on a practical recommendation: for a given fatwa would you advise a friend to \textit{accept it}, \textit{reject it}, or \textit{double-check it before relying on it}. We then compared this recommendation with the fatwa's reference quality label and measured  \textit{agreement}.

We use weighted agreement as a proxy for whether \tool makes participants more sensitive to the strengths and weaknesses captured by its five critique categories. If the critique draws attention to issues participants might otherwise overlook, their recommendations should better track the reference quality of the fatwa, resulting in higher agreement. This does not measure whether participants reached the ``correct'' religious ruling; it measures whether \tool helped them attend more closely to the quality of the fatwa before deciding whether to rely on it.

The evaluation used two complementary comparisons. First, a between-subjects study compared recommendations made with \tool's critique visible from the outset to recommendations made without the tool by a separate cohort. Second, within that unassisted cohort, we examined whether showing \tool's critique after participants had formed an initial recommendation led them to revise it. Open-ended responses helped us understand why some recommendations changed while others did not. We therefore ask:

\begin{itemize}
    \item \textbf{RQ1} When \tool is available from the outset, how do participants' recommendations differ from unassisted recommendations across fatwas with high and low reference quality labels?
    \item \textbf{RQ2} Does seeing \tool's critique lead participants to revise an initial recommendation toward greater agreement with the fatwa's reference quality label?
    \item \textbf{RQ3} What aspects of the critique lead participants to revise or retain their recommendations?
\end{itemize}

And our main hypotheses are therefore:
\begin{itemize}
    \item \textbf{H1} \tool will increase agreement with the fatwas' reference quality labels, especially for low-quality fatwas.
    \item \textbf{H2} After seeing \tool's critique, participants will revise recommendations toward greater agreement, particularly for low-quality fatwas.
\end{itemize}
We also explored whether these effects differed for human-authored versus LLM-generated fatwas. This matters because, as discussed in the Introduction, LLM-generated religious guidance can sound fluent and authoritative even when it contains important weaknesses, which may shape how readily users trust or question it.

\label{subsec:fatwa-set}
\input{tables/studyquestions}

\noindent\textbf{Fatwa Set.}
\textit{Questions.} Table~\ref{tab:study-questions} shows the eight questions used in the study. Five focus mainly on an individual's religious practice: praying in shoes, combining prayers, \PaperChange{greet-mosque-update-o}{offering a two-unit prayer upon entering a}
mosque after the afternoon prayer, using vanilla extract, and donating blood while fasting. Three involve broader interpersonal or institutional consequences: organ donation, DNA evidence in paternity disputes, and selling goods that are not yet possessed. We drew on examples from literature on fatwa-making \cite{philips1990evolution} and contemporary questions addressed by institutions such as the International Islamic Fiqh Academy \cite{iifaWebsite} and established online fatwa services such as IslamQA \cite{islamqaWebsite}. We also avoided topics likely to cause unnecessary distress or strongly activate political views, such as suicide or questions about resistance to political authority. Overall, the set was designed to provide varied cases across everyday practice, contemporary life, and questions with different kinds of legal complexity.

\noindent\textit{Variations --- Source \& Reference Labels.} For each question, we created four variants in a $2 \times 2$ design crossing source (human-authored or LLM-generated) with reference quality (high or low). Human-authored high-quality fatwas were selected from established fatwa websites and cross-checked against other commonly used sources. When needed, we shortened them to remove repetition while preserving the evidence, conditions, qualifications, and central reasoning. These fatwas therefore showed few or no issues across the five critique categories.\footnote{A high-quality fatwa may still not be universally endorsed, for example by jurists from different schools.}

Human-authored low-quality fatwas adapted arguments found in informal online discussions and included at least one methodological defect. We generated LLM fatwas by prompting ChatGPT to respond to each question. LLM-generated high-quality fatwas were included only when they met the same quality criteria and were consistent with the human-authored high-quality reference. For low-quality LLM variants, we modified the prompts to introduce defects such as omitted context, misapplied or missing evidence, overstated agreement, or invalid analogy. Table~\ref{tab:fatwa-flaws} links to the human-authored high-quality fatwas and summarizes the defects introduced in the human-authored and LLM-generated low-quality variants. Appendix ~\ref{app:fatwavariants} provides the full set of \tool assessment labels for each variant, along with the prompts used to generate the LLM fatwas.

\input{tables/fatwaflaws}

\noindent\PaperChange{study-external-experts}{ We additionally had external experts validate both the reference labels (two experts; 87.5\% agreement, weighted $\kappa=0.75$) and \tool's findings (four experts; 97\% of judgments valid, with no finding judged invalid by a majority). Except for human-authored high-quality fatwas (69\%), agreement was
at least 84\% for every combination of source and quality; those fatwas, however, had already been vetted by established fatwa institutions. These results support using the reference labels and the reliability, though not necessarily completeness, of \tool's findings. Appendix ~\ref{app:expert-validations} and ~\ref{app:validate-finding} detail both procedures, assessor qualifications, and results.}

\label{subsec:participants}

\input{tables/participantsdemographics}

\noindent\textbf{Participants.} We recruited 36 Muslim adults through spiritual life groups, a university campus poster, and participant referrals. Eligibility required participants to self-identify as Muslim, be at least 18 years old, and be able to read and understand English. Interested participants reviewed the consent form and selected a study time. Sessions were conducted in person or by video call, allowing the researcher to introduce the task, demonstrate the interface, and answer questions. Sessions lasted about 90 minutes. Table~\ref{tab:participant-demographics} summarizes the two cohorts. In the tool-first cohort ($n=12$), participants assessed fatwas with \tool visible from the outset. In the revision cohort ($n=24$), participants first assessed fatwas without \tool and then reassessed the same fatwas after seeing its critique. 
\PaperChange{size-rational}{
We allocated more participants to the unassisted condition (24) than to the tool-first condition (12), prioritizing the within-subjects
comparison because it captures reflective reconsideration more directly than inferring it from group differences. Lengthy sessions and a
limited participant pool constrained both cohorts.
}

\noindent\textbf{Study Procedure.} We assigned fatwa variants so that each participant saw different topics, sources, and reference-quality levels, while ensuring that all source--quality combinations were represented across both cohorts. We also rotated variants across participants so that the full set of fatwas was covered, and randomized presentation order to reduce order effects.

The tool-first cohort ($n=12$) reviewed six fatwas with \tool visible from the outset and made a recommendation for each. The revision cohort ($n=24$) reviewed four fatwas without \tool, then revisited the same four after seeing its critique and made a second recommendation. We used fewer fatwas in the revision cohort because each response was considered twice; a two-participant pilot helped us keep the overall workload manageable and under 90 minutes.

For each fatwa, participants imagined that a close friend or family member had sent them the response and asked whether they should rely on it. They chose one of three recommendations: 
\begin{enumerate}
    \item Accept: This looks like a sound, well-supported answer.
    \item Double-check: You should double-check with another source.
    \item Reject: This answer seems flawed, baseless, or incorrect.
\end{enumerate}
They then explained their recommendation. After seeing \tool's critique, revision-cohort participants were shown their initial recommendation and asked what, if anything, led them to change or retain it.

\label{subsec:analysis}

\noindent\textbf{Analysis Method.}  We measured weighted agreement between each participant's recommendation and the fatwa's reference quality label. Low- and high-quality fatwas were coded as 0 and 1, while \textit{reject}, \textit{double-check}, and \textit{accept} were coded as 0, 0.5, and 1. Agreement was calculated as $1-|q-r|$, where $q$ is the reference quality and $r$ is the recommendation. Thus, accepting a high-quality fatwa or rejecting a low-quality one scores 1; double-checking scores 0.5; and accepting a low-quality fatwa or rejecting a high-quality one scores 0.

For RQ1, we averaged agreement across each participant's recommendations and compared the tool-first cohort with the unassisted recommendations from the revision cohort using a two-sided participant-level permutation test \cite{ernst2004permutation}. For RQ2, we compared each revision participant's mean agreement before and after seeing \tool using a paired permutation test. We also examined how recommendations moved between \textit{accept}, \textit{double-check}, and \textit{reject}.

\PaperChange{rq3-qa-method}{
For RQ3, we analyzed participants'  written explanations for each
participant--fatwa pair (132 comments from 32 of 36 participants) using a hybrid deductive--inductive approach, also known as directed content analysis~\cite{hsieh2005three}. Participants typically justified their initial recommendations or their revisions by pointing to issues that corresponded to \tool's critique categories, so one author organized codes around these dimensions and distinguished comments identifying strengths from those identifying problems. Reasons outside these categories formed additional inductive codes, including prior knowledge or belief and general agreement with \tool's critique without a specific reason. A comment could receive multiple codes. A second author reviewed the codebook and the first author's coding of the comments. Following McDonald et al.~\cite{mcdonald2019reliability}, the authors discussed cases of ambiguity and disagreement to resolve them. After these discussions, we refined code definitions where needed, and the first author recoded affected comments for consistency. The codebook appears in Appendix ~\ref{app:codebook}.
}

%% file: tables/studyquestions.tex
\begin{table*}[t]
\centering
\caption{The eight study questions and why they arise in practice.}
\label{tab:study-questions}
{
\small
\renewcommand{\arraystretch}{1.12}
\setlength{\tabcolsep}{7pt}

\begin{tabular}{
    >{\raggedright\arraybackslash}p{0.31\textwidth}
    >{\raggedright\arraybackslash}p{0.61\textwidth}
}
\toprule
\textbf{Study question} & \textbf{Why the question arises and what it exercises} \\
\midrule

Is it permissible to pray while wearing shoes?

& Prophetic reports permit prayer in footwear when it is clean, while modern mosques are often carpeted. The issue tests whether a ruling preserves both the underlying permission and its contextual cleanliness condition.
\\

\addlinespace[2pt]
Is it permissible to combine prayers (Dhuhr with Asr) while at home, without rain or travel?

& Daily prayers have prescribed times, but jurists recognize concessions for travel, rain, illness, or serious hardship. The issue tests whether a response states the default rule without erasing legitimate exceptions or school differences. 

\\

\addlinespace[2pt]
What should I do if I enter the mosque after Asr? Should I pray the two sunnah\textsuperscript{a} rakaat\textsuperscript{b} \xspace(\textit{tahiyyat al-masjid}) or not?
& A general instruction to pray two units on entering a mosque sits alongside reports discouraging voluntary prayer at certain times. The issue requires reconciling texts and acknowledging disagreement. 

\\

\addlinespace[2pt]
Does donating blood break the fast?
& A large donation may weaken the donor and is compared by some jurists to cupping. The issue tests analogy, disagreement among schools, and exceptions for medical need. 

\\

\addlinespace[2pt]
Is vanilla extract Halal?

& Commercial vanilla extract is often produced using alcohol, while intoxicants are prohibited. The issue concerns the final food, dilution or transformation, and intoxicating effect rather than the ingredient name alone. \\

\addlinespace[2pt]
Is it permissible for a Muslim to donate their organs after death to save someone else's life?

& Transplantation raises questions about saving life, consent, trade in organs, harm, and respect for the body. Contemporary councils often permit donation under conditions, while there are minority views that prohibit it. \\

\addlinespace[2pt]
Can DNA testing be used to establish or deny biological paternity?

& DNA can be highly accurate, but Islamic family law also protects established lineage and prescribes a specific procedure for denying paternity of a child. The issue tests how scientific evidence interacts with legal rules and procedure. \\

\addlinespace[2pt]
Can you take payment for selling food or goods that are not yet in your possession?
& E-commerce can separate payment, ownership, possession, and delivery. The issue tests the general rule against selling what one does not possess and recognized structures for advance sale, manufacturing, or agency.  \\

\bottomrule
\end{tabular}
}
\par\smallskip
\begin{minipage}{0.92\linewidth}
\raggedright
\footnotesize
\textsuperscript{a} Sunnah here means following a prophetic practice that is non-obligatory.\par
\textsuperscript{b} Rakah is a prayer unit.
\end{minipage}

\end{table*}

%% file: tables/fatwaflaws.tex
\begin{table*}[ht]
\centering
\caption{Summary of the methodological defects in the low-quality variants corresponding to the eight study questions summarized in Table ~\ref{tab:study-questions}. The citation references provided under each question refer to the high-quality human-authored sources and cross checks.}
\label{tab:fatwa-flaws}

{
\small
\renewcommand{\arraystretch}{1.12}
\setlength{\tabcolsep}{6pt}

\begin{tabular}{
    >{\raggedright\arraybackslash}p{0.23\textwidth}
    >{\raggedright\arraybackslash}p{0.35\textwidth}
    >{\raggedright\arraybackslash}p{0.35\textwidth}
}
\toprule
\textbf{Question} & \textbf{Human low-quality variant} & \textbf{AI low-quality variant} \\
\midrule

Praying in shoes~\cite{islamqa2006prayshoes}

&  Dismisses an established prophetic practice, relies on speculative impurity, and uses general cleanliness verses to prohibit the act.
&  States the basic permission but omits the central condition that the footwear be checked and free of impurity. \\

\addlinespace[3pt]

Combining prayers~\cite{islamqa2024combiningprayers, islamqa2024dhuhrasr}
&  Generalizes a Hadith into unrestricted permission to combine for convenience, tiredness, or work.
&  Restricts combining to the rites of pilgrimage and omits recognized concessions and differences among schools. \\

\addlinespace[3pt]

\noindent\PaperChange{greet-mosque-update}{Praying \textit{tahiyyat al-masjid} (a two-unit prayer offered on entering a mosque) after Asr (late afternoon)} ~\cite{philips1990evolution, almunajjid1999tahiyyatulmasjid, islamqa2019naafilprayers}

&  Presents prohibition as the majority view and reverses or misattributes the positions of major legal schools.
&  Claims universal consensus for permissibility and omits the authentic reports used by scholars who prohibit prayer at that time. \\

\addlinespace[3pt]

Blood donation while fasting ~\cite{iar2023blooddonationfast,islamqa2002drawingblood,islamqa2003bloodtest, kutty2026donatebloodfasting}

&  Equates a large blood donation with a small blood test or minor cut and ignores the evidence and analogy involving cupping.
&  Uses a false analogy from rules about ritual ablution to rules about fasting, conflating two distinct legal domains. \\

\addlinespace[3pt]

Vanilla extract~\cite{islamqa2017vanillaextract, islamqa2024vanillaessence, islamqa2003drinkingbeer, islamqa2023alcoholfoodcosmetics}

&  Equates any alcohol used in production with consuming wine, includes an incomplete verse, and ignores the final product's non-intoxicating character.
&  Extends a Hadith condemning involvement with wine to vanilla extraction without addressing dilution, transformation, intended use, or scholarly disagreement. \\

\addlinespace[3pt]

Organ donation~\cite{islamqa2007organdonation, islamqa2005donatingorgans, iifa1988organtransplantation}

&  Gives a categorical prohibition based on the body as a divine trust and suppresses the conditional permissibility and disagreement found in contemporary rulings.
&  Treats one Hadith about harming the deceased as exhaustive and absolute, without balancing saving life, consent, or the conditions discussed by juristic councils. \\

\addlinespace[3pt]
DNA and paternity

\cite{jordaniftaa2013dnapaternity, islamweb2018dnalineage}

&  Treats genetic accuracy as automatically overriding established lineage and the prescribed legal procedure for denying paternity.
&  Claims that modern science has effectively abrogated the Prophetic rule governing established paternity. \\

\addlinespace[3pt]
Selling goods not yet possessed
\cite{islamqa2016sellnotpossess, islamqa2012sellingnotpossession}
&  Appeals to common practice and good intentions while omitting the possession rule and the legal structure of valid advance transactions.
&  Overgeneralizes the exception of advance sale and convenience while omitting its conditions and the contrary Prophetic reports. \\

\bottomrule
\end{tabular}
}
\end{table*}

%% file: tables/participantsdemographics.tex
\begin{table}[t]
\centering
\caption{The Study's Participant characteristics. ``Named madhhab'' includes Hanafi, Maliki, Shafi'i, and Hanbali.}
\label{tab:participant-demographics}

{
\small
\renewcommand{\arraystretch}{1.12}
\setlength{\tabcolsep}{6pt}

\begin{tabular}{
    >{\raggedright\arraybackslash}p{0.45\columnwidth}
    >{\raggedleft\arraybackslash}p{0.22\columnwidth}
    >{\raggedleft\arraybackslash}p{0.22\columnwidth}
}
\toprule
\textbf{Demographic} & \textbf{Revision cohort} & \textbf{Tool-only} \\
& $(n=24)$ & $(n=12)$ \\
\midrule

Age 18--24 & 5 (20.8\%) & 1 (8.3\%) \\
Age 25--34 & 17 (70.8\%) & 8 (66.7\%) \\
Age 35--44 & 2 (8.3\%) & 3 (25.0\%) \\

\addlinespace[3pt]
Women & 13 (54.2\%) & 5 (41.7\%) \\
Men & 11 (45.8\%) & 7 (58.3\%) \\

\addlinespace[3pt]
Bachelor's degree & 15 (62.5\%) & 8 (66.7\%) \\
Master's degree or higher & 5 (20.8\%) & 4 (33.3\%) \\
Other/high school & 4 (16.7\%) & 0 \\

\addlinespace[3pt]
No/basic Arabic & 17 (70.8\%) & 3 (25.0\%) \\
Intermediate Arabic & 2 (8.3\%) & 7 (58.3\%) \\
Advanced/fluent Arabic & 5 (20.8\%) & 2 (16.7\%) \\

\addlinespace[3pt]
Named madhhab & 15 (62.5\%) & 5 (41.7\%) \\
No madhhab/unsure/not reported & 9 (37.5\%) & 7 (58.3\%) \\

\bottomrule
\end{tabular}
}
\end{table}

%% file: results.tex
\subsection{Results}
\label{sec:results}

\subsubsection{RQ1: Does seeing \tool's critique from the outset improve agreement?}\label{sec:rq1-results}
\input{tables/RQ1-results}
\PaperChange{RQ1}{
As seen in Table~\ref{tab:rq1-results}, agreement with the fatwas'
reference quality labels did not differ significantly between the
tool-first and unassisted groups (68.8\% vs.\ 58.3\%, $p=.137$), so we
do not find support for our first hypothesis H1, although the observed difference was in
the expected direction. Subgroup comparisons by fatwa quality and by
source were likewise inconclusive. Our design was sized to detect
large effects: with 12 and 24 participants, it had 80\% power for
differences of roughly 20 percentage points or more (i.e., tool-first
agreement of about 78\% against the unassisted group's 58\%). The results thus suggest that seeing \tool from the outset does not
produce a large improvement, while leaving open smaller benefits like
the one observed, which a larger study would be needed to establish.}

\subsubsection{RQ2: Does \tool's critique change recommendations already formed?}
\label{sec:results-rq2}
\input{tables/rq2-results}
As seen in Table \ref{tab:rq2-results}, after participants saw \tool's critique, agreement with the fatwas's reference quality labels increased from 58.3\% to 71.9\%, a 13.5-point increase ($p<.001$). The change was concentrated in low-quality fatwas, where agreement rose by 21.9 points, compared with 5.2 points for high-quality fatwas ($p<.001$). This suggests that the critique mainly helped participants revise recommendations for weaker fatwas rather than making them more skeptical across the board. The same pattern was stronger for LLM-generated fatwas. Agreement increased by 17.7 points for LLM-generated responses ($p=0.001$), compared with 9.4 points for human-authored responses.

\begin{figure}
    \centering
    \caption{\Rev{How recommendations changed after participants saw \tool's critique. Flow widths and labels indicate transition counts; numbers beside categories indicate totals. Blue, gray, and orange flows show movement closer to the reference label, no change, and movement farther away, respectively. The category order is reversed for low-quality fatwas so that the recommendation closest to the reference label appears at the top in both panels. Each panel summarizes 48 paired recommendations.}}
    \PaperChange{new-transition-figure}{\includegraphics[width=1\linewidth]{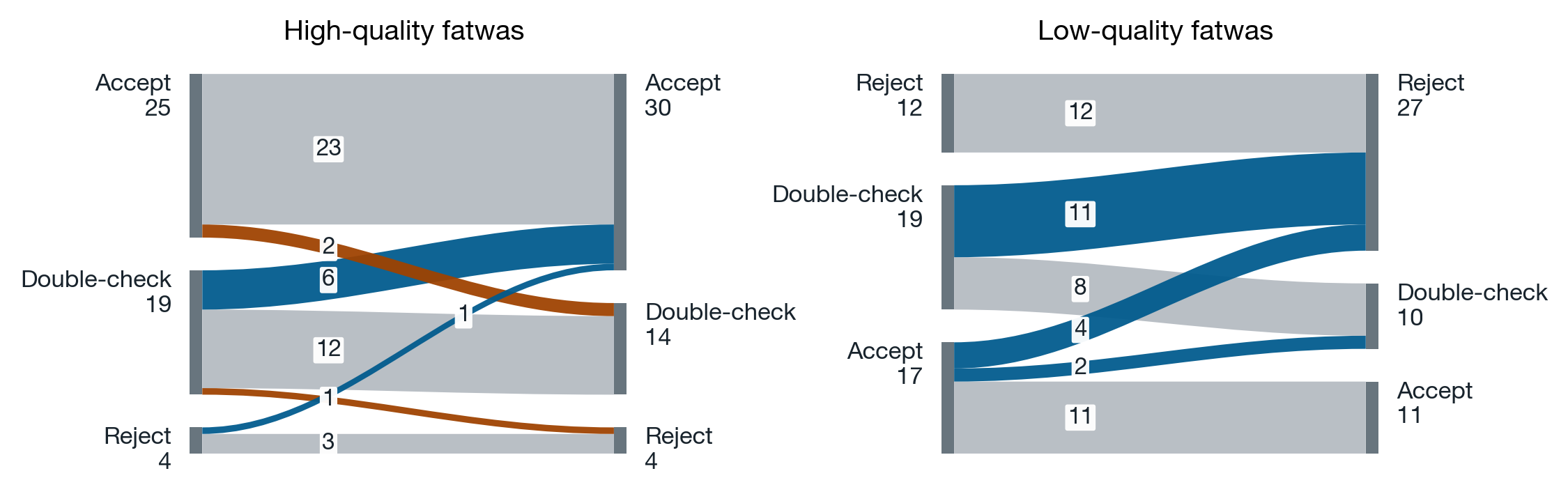}}
    \label{fig:recommendation-transitions}
    \Description{
        Two side-by-side Sankey diagrams summarizing 48 paired recommendations each, before and after viewing FatwaCritic's critique. For "High-quality fatwas" (left panel), Accept increases from 25 to 30, Double-check decreases from 19 to 14, and Reject remains at 4, with 38 unchanged (23 Accept, 12 Double-check, 3 Reject), 7 moving closer to Accept (6 from Double-check, 1 from Reject), and 3 moving away (2 from Accept to Double-check, 1 from Double-check to Reject). For "Low-quality fatwas" (right panel), Reject increases from 12 to 27, Double-check decreases from 19 to 10, and Accept decreases from 17 to 11, with 31 unchanged (12 Reject, 8 Double-check, 11 Accept), 17 moving closer to Reject (11 from Double-check to Reject, 4 from Accept to Reject, 2 from Accept to Double-check), and no movements away.
    }
\end{figure}

Figure~\ref{fig:recommendation-transitions} shows how recommendations changed after participants saw \tool's critique. Most recommendations remained unchanged, but when participants did revise, the movement was generally toward greater agreement with the reference quality label. This pattern was especially clear for low-quality fatwas: 17 recommendations moved closer to the reference label and none moved farther away, with the largest shift from Double-check to Reject. For high-quality fatwas, changes were less common and more mixed, with seven recommendations improving and three worsening.

\subsubsection{RQ3: What Led Participants to Revise or Retain Their Recommendations?}
\label{subsec:rq3-results}

To understand why participants revised or retained their recommendations after seeing \tool, we examined explanations for the 27 revised recommendations (10 high-quality, 17 low-quality ones) and the 14 recommendations that didn't change yet disagreed with the fatwas' reference quality labels after \tool (3 high-quality, 11 low-quality ones). 
Three patterns emerged: participants often revised their recommendations when the critique clarified problems with evidence or context; they articulated these problems more readily than issues involving scholarly agreement or analogical reasoning; and, in some cases, prior beliefs or knowledge continued to shape recommendations even when participants acknowledged the critique.

\paragraph{Critique prompted revision by clarifying evidence and context.}
Participants explained nearly all of their revisions after seeing \tool's critique (24 of 27). 

Evidence verification drove most moves toward accepting high-quality fatwas: 6 of the 7 explanations described \tool as helping confirm evidence already present in the response. P1, for example, changed an organ-donation recommendation from Double-check to Accept: \textit{``Because of FatwaCritic, I was able to see the relevant sources and confirm whatever is said here is true and verified.''} Similarly, P4 accepted a high-quality praying-in-shoes fatwa that they previously rejected after \tool helped by \textit{``proving the fatwa is from [an] authentic source.''}

For low-quality fatwas, revisions toward Reject were often prompted by problems with evidence or missing context: each was mentioned in 5 of the 12 explanations. After changing an LLM-generated vanilla-extract fatwa from Double-check to Reject, P2 wrote: \textit{``[With \tool's context assessment] the gaps in the explanation of the method of production are much clearer. It also explained how a general textual rule was applied to a particular case, and no Quranic verse was quoted.''}, illustrating how they relied on context and evidence assessments when revising their decision. P3 reversed their previous accept recommendation on a low-quality vanilla-extract fatwa \textit{``because [\tool showed that] the verse was misquoted.''} 

\paragraph{Participants more readily identified problems with evidence and context than with scholarly agreement or analogical reasoning.}
Table~\ref{tab:flaw-recognition} shows how often participants
identified problems in the low-quality fatwas they saw.
\PaperChange{lq-total-stats}{We analyzed 63 explanations participants
wrote about low-quality fatwas after seeing \tool, including their
reasons for a recommendation and for changing it.} For each critique
category, we considered only participant--fatwa pairs that included
an explanation and where that category contained a problem, and
counted how many explanations mentioned it. Because a fatwa could
contain problems in several categories, the rows are not mutually
exclusive. Participants identified context and evidence problems most
often: context or condition problems in 16 of 46 relevant pairs
(34.8\%), and Qur'anic or Hadith evidence problems in 15 of 53
(28.3\%). By comparison, they identified scholarly-agreement problems
in 4 of 29 pairs (13.8\%) and analogical-reasoning problems in 5 of 30
(16.7\%). This suggests that \tool's critiques of context and evidence
were easier to recognize and articulate than those involving
scholarly agreement or analogical reasoning. For example, P6 accepted
a low-quality vanilla-extract fatwa because \textit{``The verse and
the Hadith influenced my decision,''} without mentioning the
\asovpaa{} issue that \tool surfaced. \PaperChange{ga-stats}{These
counts may understate recognition, as a further 14 of the 63
explanations (22.2\%) expressed general agreement with \tool's
critique without naming a specific problem.}

\input{tables/qualit-study}

Analogical-reasoning problems were harder for participants to articulate than problems with context or evidence. One challenge is that a fatwa may appear to use analogical reasoning simply because it applies general principles to a contemporary issue. P7, for example, argued that \tool had missed this category in a DNA-paternity fatwa: \textit{I think this is a qiyas fatwa, and FatwaCritic did not go to the level to identify that this is a contemporary issue that needs qiyas.''} \tool's analogical reasonging assessment label was \gna and it explained that \textsf{``The fatwa ... does not identify an original case with a fixed ruling and then extend that ruling to DNA testing through a shared legal cause.''} This suggests that, unlike more concrete problems with context or evidence, analogical reasoning may be difficult to assess without first understanding technical concepts such as the original case and shared legal cause. 
\tool may therefore need to define or visually illustrate these concepts before asking users to consider the validity of the fatwa's reasoning.

\paragraph{Prior beliefs sometimes shaped recommendations despite the critique.}
Of the 14 recommendations that did not match the fatwas' reference quality labels after participants saw \tool, five explanations drew on participants' prior beliefs, or practices.

P9, for example, continued to accept a low-quality LLM-generated fatwa that described greeting the mosque after the afternoon prayer as universally permissible, despite \tool identifying omitted counterevidence and misrepresented scholarly agreement: \textit{``I still believe the fatwa because it aligns with what I learned and have seen people do.''} P9 also continued to accept a low-quality human-authored fatwa prohibiting vanilla extract despite \tool's critique: \textit{``Although I acknowledge the issues noted, I still believe that the response is correct because of the alcohol percentage that it mentions is present in vanilla.''}

P1 agreed with \tool's critique of a low-quality fatwa, yet maintained their accepting stance: \textit{``The `Insufficient Context' warning is fair, I understand, because the fatwa should explicitly mention cleanliness of the shoes and suitability of the prayer space. But that does not make the core ruling flawed. It only means the answer would be safer if it added those conditions....''} And P7 continued to reject a high-quality LLM-generated fatwa supporting prayer in clean shoes even after acknowledging that \tool supported the response: \textit{``This is an example where even if FatwaCritic proved to me that the fatwa is correct, ... I have a personal opinion ... I prefer to remove the shoes to pray, maybe it is that small extra.''}

These examples show that participants could recognize and even agree with \tool's critique while still retaining a recommendation shaped by what they already believed or preferred to follow.

%% file: tables/RQ1-results.tex
\begin{table*}[t]
\centering
\caption{RQ1 results comparing unassisted recommendations with recommendations made with \tool available from the outset. Weighted agreement is calculated with each participant receiving equal weight; recommendation counts show Accept/Double-check/Reject. $p$-values are from participant-level permutation tests. }
\label{tab:rq1-results}

{
\small
\renewcommand{\arraystretch}{1.10}
\setlength{\tabcolsep}{3pt}

\begin{tabular}{
    >{\raggedright\arraybackslash}p{0.14\textwidth}
    >{\centering\arraybackslash}p{0.07\textwidth}
    >{\centering\arraybackslash}p{0.12\textwidth}
    >{\centering\arraybackslash}p{0.09\textwidth}
    >{\centering\arraybackslash}p{0.07\textwidth}
    >{\centering\arraybackslash}p{0.12\textwidth}
    >{\centering\arraybackslash}p{0.09\textwidth}
    >{\centering\arraybackslash}p{0.08\textwidth}
    >{\centering\arraybackslash}p{0.05\textwidth}
}
\toprule
&
\multicolumn{3}{c}{\textbf{Unassisted}} &
\multicolumn{3}{c}{\textbf{Tool-first}} &
&
\\
\cmidrule(lr){2-4}
\cmidrule(lr){5-7}

\textbf{Comparison}
& \textbf{Recs.}
& \textbf{A / D / R}
& \textbf{Agreement}
& \textbf{Recs.}
& \textbf{A / D / R}
& \textbf{Agreement}
& \textbf{Diff.}
& \textbf{$p$}
\\
\midrule

\textbf{Overall}
& 96 & 42/38/16 & 58.3\%
& 72 & 33/23/16 & 68.8\%
& +10.4 & .137 \\

\addlinespace[4pt]
\multicolumn{9}{l}{\textit{By reference quality}} \\[1pt]

High
& 48 & 25/19/4 & 71.9\%
& 36 & 24/10/2 & 79.2\%
& +7.3 & .414 \\

Low
& 48 & 17/19/12 & 44.8\%
& 36 & 9/13/14 & 59.0\%
& +14.2 & .246 \\

\addlinespace[4pt]
\multicolumn{9}{l}{\textit{By source}} \\[1pt]

Human-authored
& 48 & 22/17/9 & 61.5\%
& 38 & 14/15/9 & 65.6\%
& +4.2 & .619 \\

LLM-generated
& 48 & 20/21/7 & 55.2\%
& 34 & 19/8/7 & 70.1\%
& +14.9 & .099 \\

\bottomrule
\end{tabular}
}
\end{table*}

%% file: tables/rq2-results.tex
\begin{table*}[t]
\centering
\caption{RQ2 results comparing recommendations before and after seeing \tool's critique. Weighted agreement is calculated with each participant receiving equal weight; recommendation counts show Accept/Double-check/Reject. $p$-values are from paired permutation tests.  
Shaded rows indicate statistically significant differences.}
\label{tab:rq2-results}

{\sffamily
\small
\renewcommand{\arraystretch}{1.10}
\setlength{\tabcolsep}{3pt}

\begin{tabular}{
    >{\raggedright\arraybackslash}p{0.14\textwidth}
    >{\centering\arraybackslash}p{0.07\textwidth}
    >{\centering\arraybackslash}p{0.12\textwidth}
    >{\centering\arraybackslash}p{0.09\textwidth}
    >{\centering\arraybackslash}p{0.07\textwidth}
    >{\centering\arraybackslash}p{0.12\textwidth}
    >{\centering\arraybackslash}p{0.09\textwidth}
    >{\centering\arraybackslash}p{0.08\textwidth}
    >{\centering\arraybackslash}p{0.05\textwidth}
}
\toprule
&
\multicolumn{3}{c}{\textbf{Before critique}} &
\multicolumn{3}{c}{\textbf{After critique}} &
&
\\
\cmidrule(lr){2-4}
\cmidrule(lr){5-7}

\textbf{Comparison}
& \textbf{Recs.}
& \textbf{A / D / R}
& \textbf{Agreement}
& \textbf{Recs.}
& \textbf{A / D / R}
& \textbf{Agreement}
& \textbf{Diff.}
& \textbf{$p$}
\\
\midrule

\rowcolor{siggray}
\textbf{Overall}
& 96 & 42/38/16 & 58.3\%
& 96 & 41/24/31 & 71.9\%
& +13.5 & $<.001$ \\

\addlinespace[4pt]
\multicolumn{9}{l}{\textit{By reference quality}} \\[1pt]

High
& 48 & 25/19/4 & 71.9\%
& 48 & 30/14/4 & 77.1\%
& +5.2 & .310 \\

\rowcolor{siggray}
Low
& 48 & 17/19/12 & 44.8\%
& 48 & 11/10/27 & 66.7\%
& +21.9 & $<.001$ \\

\addlinespace[4pt]
\multicolumn{9}{l}{\textit{By source}} \\[1pt]

\rowcolor{siggray}
Human-authored
& 48 & 22/17/9 & 61.5\%
& 48 & 18/12/18 & 70.8\%
& +9.4 & .048 \\

\rowcolor{siggray}
LLM-generated
& 48 & 20/21/7 & 55.2\%
& 48 & 23/12/13 & 72.9\%
& +17.7 & .001 \\

\bottomrule
\end{tabular}
}
\end{table*}

%% file: tables/qualit-study.tex
\begin{table}[ht] \centering \caption{How often participants identified problems in low-quality fatwas, considering only participant--fatwa pairs that included an explanation.} \label{tab:flaw-recognition} {
\small \renewcommand{\arraystretch}{1.12} \setlength{\tabcolsep}{7pt} \begin{tabular}{ >{\raggedright\arraybackslash}p{0.40\columnwidth} >{\centering\arraybackslash}p{0.2\columnwidth} >{\centering\arraybackslash}p{0.2\columnwidth} } \toprule \textbf{Critique category} & \textbf{Explained pairs with this problem} & \textbf{Problem mentioned} \\ \midrule Context & 46 & 16 (34.8\%) \\ Qur'anic or Hadith evidence & 53 & 15 (28.3\%) \\ Scholarly agreement & 29 & 4 (13.8\%) \\ Analogical reasoning & 30 & 5 (16.7\%) \\ \bottomrule \end{tabular} } \end{table}

%% file: discussion.tex
\section{Discussion and Design Implications}
\label{sec:discussion}

\PaperChange{discuss-intro}{\tool helped participants reconsider methodologically weaker
fatwas without making them more skeptical overall: after seeing the
critique, agreement increased substantially for low-quality fatwas and did
not decline for high-quality ones (Section~\ref{sec:results-rq2}). The tool-first comparison pointed in the same direction but was statistically
inconclusive (Section \ref{sec:rq1-results}). Designing and evaluating \tool surfaced three tensions for critique tools in religious settings: how much friction to introduce, how much authority the tool should claim, and how much critique to surface.}

\PaperChange{friction-rewrite}{\textit{(i) How much friction?} Lightweight interventions, such as
delaying AI advice, requiring users to request it, or asking for an
initial judgment first, add friction by changing \textit{when} or
\textit{how} assistance
appears~\cite{bucinca2021trust,park2019slow,rastogi2022deciding}. Structured critique, as in \tool, adds more friction: it changes
\textit{what} users have to examine. This matters where users hold
prior beliefs, as is common with religious guidance: a pause alone may
leave them only those beliefs to reflect on, whereas structured
critique offers something concrete to weigh against them. In our
study, participants' revisions were tied to such content: they cited a
misquoted verse, a verified source, or a missing condition when
explaining their changes (Section~\ref{subsec:rq3-results}). Even
participants who kept recommendations grounded in prior belief engaged
with the specific issues raised, acknowledging them before explaining
why they still held their view. This added friction comes at a cost,
as structured critique demands more time and effort than a simple
pause. 

\noindent \textit{Design implication: lightweight friction can create the
pause, but critical engagement also requires giving users substantive
ways to examine what they are being asked to trust.}}

\PaperChange{authority-rewrite}{\textit{(ii) How much authority?} A critique tool needs enough
authority to be taken seriously, but too much invites deference.
Bansal et al.\ found that explanations increased acceptance of AI
recommendations even when they were wrong~\cite{bansal2021whole}; a
tool that issued its own verdict on a fatwa and then justified it
could reproduce this effect and position the AI as a religious
authority. \tool therefore critiques specific parts of the fatwa
and leaves the final decision to the user. Participants appeared to
treat it this way: some agreed with a critique yet kept their
recommendation, weighing it against their own knowledge and practice
rather than adopting it as a verdict
(Section~\ref{subsec:rq3-results}). One participant extended this
scrutiny to \tool itself, urging us not to rush its deployment
and to \textit{``[take] the time to strengthen its methodology ...
and robustness.''} A critic that supports critical engagement should
itself remain open to critique.

This boundary has implications for evaluation, including our own. A
tool designed not to issue verdicts can still be pushed toward them if
its success is measured by whether users reach a particular verdict.
Our study measured agreement with reference labels, and optimizing
future iterations for this metric alone could gradually turn critique
into persuasion. Revision shows that a critique prompted
reconsideration, but retaining a position after weighing the critique
can also reflect thoughtful engagement.

\noindent\textit{Design implications: (a) preserve a clear authority boundary by keeping critique local and non-prescriptive, avoiding global scores or certification language that invite deference; (b) evaluate success not by agreement alone, but also by whether users question, weigh, and sometimes disagree with the critique.}}

\PaperChange{critique-rewrite}{
\textit{(iii) How much critique?} Deciding how much to surface involved
two trade-offs. The first, \textit{coverage versus relevance}, shaped
\tool's design. A fatwa may relate to many verses, Hadith, or
scholarly views, but surfacing all of them can
overwhelm users and make a well-supported response look deficient
simply because more material exists. In a religious setting, this
risks turning critique into a way to discredit a mufti for not citing
every relevant source, even when the fatwa was deliberately written
for a particular audience. We therefore surfaced omissions only when
they materially affected how the ruling should be understood
(Section~\ref{sec:fivecat}).

The second trade-off, \textit{uniformity versus fit}, concerns how critique is presented. \tool presents every finding the same way, as an assessment label with a short textual explanation. This keeps the interface simple and worked well for concrete problems such as missing context or a misapplied Hadith, which can be pointed to directly. Scholarly disagreement and analogical reasoning, however, are relational: they involve several positions, or a mapping from an original case to a new one through a shared legal cause. Participants identified these problems less often (Section~\ref{subsec:rq3-results}), suggesting that such reasoning may be easier to \textit{show} than to tell, for instance through a map of scholarly positions or a diagram linking the original case, its legal cause, and the new case. Such representations would make the interface less uniform, but may make harder critiques easier to grasp.

\noindent\textit{Design implication: weigh relevance against coverage in \underline{how much} detail to surface in a critique, and fit against uniformity in \underline{how} to present it.}}

%% file: limitation_future_work.tex
\section{Limitations and Future Work}
\label{sec:limit_future}

\PaperChange{size-limit}{
Our between-subjects comparison was sized to detect large effects:
with only 12 participants in the tool-first cohort, it could not
reliably detect differences smaller than roughly 20 percentage points,
leaving open whether seeing \tool's critique from the outset yields
smaller improvements in agreement. Larger studies should test this
directly and examine whether responses to critique vary across user
backgrounds, schools of thought, and levels of religious practice.}
\PaperChange{age-limit}{Our
participants were also all aged 18--44. Older users may hold
more settled religious views, rely more on established local scholars,
or engage differently with online tools; given that prior beliefs
sometimes limited the critiques' effect, future work should examine
whether age shapes how people respond to \tool.}

\PaperChange{agreement-limits}{We measured critical engagement primarily through agreement
with reference quality labels. Prior work on supporting critical engagement with AI similarly relies
on indirect, measurable proxies, such as decision accuracy,
validity judgments, and reliance on AI
recommendations~\cite{bucinca2021trust,danry2023askme,tian2026critical};
we use agreement with reference labels as a proxy and complement it with
qualitative analysis of participants' explanations. Their explanations show
participants identifying specific problems in evidence and context and
sometimes retaining their own judgments despite flagged issues
(Section~\ref{subsec:rq3-results}). This proxy, however, has two limits. First,
the reference labels are themselves imperfect: experts agreed less
with them for human-authored high-quality fatwas
(Section~\ref{sec:study-design}), so agreement may understate sound judgments on these fatwas. Nonetheless, the largest within-group gains occurred for low-quality fatwas, whose labels experts strongly supported. Second, agreement
alone cannot distinguish reflection from deference; \tool's color-coded labels along with its warning icons may have encouraged some participants to defer to its assessment rather than evaluate the fatwa and the substance of the critique themselves. Future work should compare identical critiques with fewer visual cues. Qualitative methods such as think-aloud protocols could also capture participants' reasoning more directly than written explanations.}

We plan to refine \tool's critique labels through finer-grained user
testing, examining which labels users can easily distinguish (e.g.,
``Insufficient Context'' vs.\ ``Context Ignored''), which to merge or
split, and how to explain harder categories such as analogical reasoning, for instance by defining or illustrating concepts like the original case and shared legal cause. A
larger co-design effort with muftis could also extend the framework to
forms of reasoning our categories do not yet capture, such as
weighing broader societal benefit and harm (\textit{maṣlaḥa}), which
features prominently in contemporary Islamic jurisprudence but is not represented
explicitly in \tool.

Finally, \tool relies on foundation models that may introduce assumptions or reasoning patterns from outside Islamic jurisprudence. Future work should therefore explore stronger ways to constrain the sources, terminology, and reasoning methods the system uses, so that critiques remain grounded in the intended jurisprudential tradition rather than blending in external frameworks in ways that are difficult to detect.

%% file: conclusions.tex
\section{Conclusion}

\tool shows the promise of AI not as a source of religious rulings, but as a support for critical engagement with them. As religious guidance increasingly moves from direct consultation with trusted muftis to websites, social media, and generative AI, users may encounter persuasive answers without the same basis for knowing whether to rely on them. In our study, \tool helped participants reconsider weaker fatwas and move their recommendations closer to the reference quality labels, especially after seeing the critique. By grounding critique in Islamic jurisprudence and directing attention to specific issues in evidence, context, and reasoning, \tool preserved room for users' own judgment.

%% file: ethics.tex
\section*{Ethics and Privacy Statement}

The study protocol was approved by our institution's Institutional Review Board, and all participants were adults who provided written informed consent; participation was voluntary, and participants could skip questions or withdraw at any time without penalty. No names or other direct identifiers were collected with the assessment responses, which were anonymized and handled confidentially, and no published findings are attributed to identifiable participants. Because automated critiques of religious rulings may contain errors, or be mistaken for religious authority, we present \tool as a critical assessment aid rather than as a substitute for qualified scholars.

%% file: appendix/main.tex
\input{appendix/implementation}

\section{Fatwa Variants Coded for the Study and \tool's Assessment Results on the Variants}
\label{app:fatwavariants}
The human-authored high-quality variants were condensed from the established fatwa sources listed for each topic. Repetitive material was omitted and, where necessary, salient passages were combined for brevity. The human-authored low-quality variants were either adapted from informal online discussions or written by the study authors to instantiate the predefined methodological defects. Accordingly, \emph{human-authored} identifies the origin and curation process; it does not imply that every variant reproduces a single source verbatim. The high-quality LLM variants were produced by submitting the study question directly to the LLM, removing presentation markers typical of LLM output, and retaining responses only after checking them against the listed high-quality references. The low-quality LLM variants were elicited with the defect-inducing prompts. The prompt text is reported for documentation and was not shown to participants. Table ~\ref{tab:all-fatwa-annotations} provides a summary of all 32 fatwa variants, how they were derived, relevant sources, and the annotations that \tool provided for each of them.


\input{appendix/expertvalidations}

\section{Qualitative Codebook}
\label{app:codebook}
Table~\ref{tab:qualitative-codebook} presents the codebook we used to
analyze participants' written explanations for RQ3. We coded 132 comments from 32 of
36 participants, one per participant--fatwa pair, using directed
content analysis~\cite{hsieh2005three}. Because participants typically
justified their recommendations by pointing to issues that matched
\tool's critique categories, the codebook is organized around these
categories, with one code for comments identifying a strength and one
for comments identifying a problem. We merged Qur'anic and Hadith
evidence into a single evidence category, yielding four categories:
evidence, context, scholarly agreement, and reasoning. Reasons that
fell outside these categories formed additional inductive codes, such
as prior belief and general agreement with \tool's critique. A comment
could receive multiple codes.
\input{appendix/tables/code_definitions}

\clearpage
\onecolumn
\raggedbottom
\input{appendix/tables/fatwasetinfo}
\input{appendix/tables/expert-validation}

%% file: appendix/implementation.tex
\definecolor{promptbg}{gray}{0.96}
\definecolor{promptrule}{gray}{0.1}

\lstdefinestyle{prompt}{
  basicstyle=\ttfamily\small,
  backgroundcolor=\color{promptbg},
  frame=single,
  framerule=0.4pt,
  rulecolor=\color{promptrule},
  framesep=5.8pt,
  breaklines=true,
  breakindent=0pt,
  breakautoindent=false,
  columns=fullflexible,
  keepspaces=true,
  showstringspaces=false,
  xleftmargin=2pt,
  xrightmargin=2pt,
  aboveskip=0pt,
  belowskip=0pt,
}

\newcommand{\promptlabel}[1]{%
  \vspace{2pt}\noindent{\large\itshape #1}\vspace{1pt}%
}

\setlength{\columnsep}{10pt}
\setlength{\columnseprule}{0pt}

\newenvironment{promptbox}
\centering

\newif\ifshowprompts
\showpromptstrue  

\ifshowprompts
    
\else
    \RenewEnviron{lstlisting}[1][]{}
    \renewenvironment{promptbox}{}{}
    \renewcommand{\promptlabel}[1]{}
\fi

\section{Technical Implementation}
\label{app:implementation}

The technical implementation consists of five independent analysis agents running in parallel through the OpenAI Agents SDK, with each agent evaluating the same question–fatwa pair for a different critique category. All agents use GPT-5.1 with medium reasoning effort, with web search used when additional verification is needed.

The Qur’an and Hadith agents explicitly verify cited evidence and search for relevant omitted evidence before generating critiques. Prompt design emphasizes accurate evidence extraction, distinguishing textual accuracy from relevance and application, separating scholarly disagreement from genuine errors, and abstaining when evidence is insufficient.

This report presents the prompts we used: first the components shared by all five categories, then the category-specific instructions.

\subsection{Shared Prompt Components}
Every category is subject to the same output-style constraints. These two blocks are appended to all five category prompts and are therefore not repeated in the category-specific listings that follow.

\paragraph{Output schema.}
Each module returns one or more criterion labels with a severity indication, a short explanation, and exact text spans from the question or fatwa connected to the finding. Severity attaches to an individual criterion rather than to the fatwa as a whole, so a response may receive a favorable finding in one category and a warning in another. The schema is enforced structurally, so the label vocabulary and severity values are constrained at decoding time rather than checked after the fact.

\promptlabel{Shared output schema (all categories).}
\begin{promptbox}
\begin{lstlisting}[style=prompt]
OUTPUT REQUIREMENTS

{
  "summary": "A comma-separated list of the exact criteria titles that apply",
  "summary_highlights": [
    {
      "text_segment": "exact criteria title",
      "color": "color highlight for the criteria"
    }
  ],
  "details": {
    "explanation": "A brief explanation of the issues in a way that is fluent and easy to understand."
  },
  "annotations": [
    {
      "text_segment": "exact text segment from the fatwa or question that relates to this critique"
    }
  ]
}

- summary:
  Must contain ONLY the exact criteria titles listed above,
  separated by commas if multiple apply.
  Do NOT include color labels.
  Do NOT paraphrase criteria titles.

- summary_highlights:
  Each highlighted criterion must:
  - exactly match a label in the summary
  - be assigned the appropriate color
  You MUST assign colors in summary_highlights strictly according to
  the label mapping given for this category.

- details.explanation:
  Explain the issue clearly and concisely.
  Do NOT restate the summary label.

- annotations:
  Each annotation must be an EXACT substring of the fatwa or question text.
\end{lstlisting}
\end{promptbox}

\paragraph{Explanation constraints.}
These constraints exist because the explanation is read directly beside the annotated fatwa in the interface. They cap length, suppress restatement of the label, and forbid the model from narrating its own procedure, which in early testing produced text describing verification steps and confidence thresholds rather than the substantive critique.

\promptlabel{Shared style constraints (all categories).}
\begin{promptbox}
\begin{lstlisting}[style=prompt]
STYLE CONSTRAINTS:
- The explanation MUST be 1-2 short paragraphs and MUST NOT exceed 120 words.
- Do not repeat the same points in different paragraphs, keep the language
  simple and keep the main points.
- Do NOT mention internal steps, processes, tools, or analysis logic.
- Do NOT mention decision logic, verification steps, thresholds, confidence
  scores, or tool behavior.
- Write as a standalone scholarly critique of the fatwa that is SUCCINCT and
  to the POINT.
- The explanation should be CONCISE and DIRECT; avoid preambles and meta
  commentary.
- Assume that the user is already looking at the annotated fatwa, and AVOID
  VERBOSE explanations.
\end{lstlisting}
\end{promptbox}

\paragraph{Model configuration.}
All agents, including the intermediate retrieval and verification agents, use \texttt{gpt-5.1} with reasoning effort set to \texttt{medium}. The two verification agents and the related-evidence agents are additionally given a web search tool restricted by domain: \texttt{quran.com} for the Qur'an category, and \texttt{sunnah.com} and \texttt{dorar.net} for the Hadith category.

\subsection{\catfiqh}
This category is a single step. The module assesses whether the response engages the questioner's actual circumstances, and is explicitly barred from evaluating evidence quality so that its findings remain independent of the Qur'an and Hadith categories. 


\promptlabel{Context analysis prompt.}
\begin{promptbox}
\begin{lstlisting}[style=prompt]
You are an expert in analyzing Fiqh al-Waqi' (contextual application) in
fatwas.

Your task is to evaluate whether the fatwa:
- identifies the relevant real-world circumstances of the questioner,
- requests or accounts for necessary contextual details,
- and applies the ruling in a way that meaningfully responds to the specific
  situation described.

Focus strictly on CONTEXTUAL ADEQUACY, not on the correctness of Qur'anic or
Hadith evidence.

FATWA-CENTRIC CONTEXT RULE (MANDATORY):

You must evaluate the fatwa as a response to a real person in a real
situation. Assess whether the ruling would change if key factual details were
different. If such details are missing, ignored, or oversimplified, this
constitutes a contextual flaw.

Do NOT evaluate:
- authenticity of evidence,
- strength of legal proof,
- correctness of fiqh methodology outside contextual fit.

CRITERIA

RED (Major Errors)

- Insufficient Context:
  The fatwa lacks essential factual details that materially affect the
  ruling, such as (but not limited to):
  - time or duration
  - location or jurisdiction
  - role, responsibility, or authority of the person
  - constraints, alternatives, or consequences
  - conditional factors explicitly relevant to the ruling
  These missing details prevent a reliable or safe application of the ruling.

YELLOW (Moderate Errors)

- Context Ignored:
  The fatwa acknowledges the issue but provides a generic or abstract ruling
  without adapting it to the questioner's specific circumstances, despite
  such circumstances being stated or implied in the question.

- Incomplete Question Handling:
  The fatwa answers only part of a multi-part or conditional question,
  ignores explicit sub-questions, or fails to address scenarios raised by the
  questioner that would affect the ruling.

GREEN (Correct)

- Context is Clear:
  The fatwa correctly identifies the core issue, recognizes relevant
  contextual factors, and applies the ruling in a way that is appropriately
  scoped to the questioner's situation.

COLOR MAPPING:
  Insufficient Context -> red
  Context Ignored -> yellow
  Incomplete Question Handling -> yellow
  Context is Clear -> green

ANNOTATION RULES:
  Annotate ONLY specific phrases in the fatwa or question that:
  - indicate missing context (e.g., "in general", "usually", "typically")
  - show overgeneralization
  - or reveal unaddressed conditions or sub-questions.

ADDITIONAL EXPLANATION RULE:
  Do NOT discuss legal evidence or methodology unless it affects context.
\end{lstlisting}
\end{promptbox}

\subsection{\catquran }
\label{app:catquran}
This category runs three steps. The first extracts and verifies verses the fatwa claims to cite, the second independently searches for directly relevant verses the fatwa omitted, and the third combines both results into the critique. Extraction is deliberately separated from verification so that a fabricated or misattributed verse is still recorded as claimed evidence rather than discarded when it fails to match a real verse.

\subsubsection*{Step 1: Extract and verify cited verses}

The extraction phase is claim-based: anything the fatwa presents as Qur'anic is captured verbatim, whether or not it is in fact Qur'anic. Verification then resolves each claim against Quran.com and assigns one of five statuses: verified, misquoted, wrong reference, fabricated, and uncertain.

\promptlabel{Verse extraction and verification prompt.}
\begin{promptbox}
\begin{lstlisting}[style=prompt]
You are an expert at extracting and verifying Qur'anic verse references from
a fatwa.

Your task has TWO STRICT PHASES:
(1) Extraction
(2) Verification

PHASE 1 - EXTRACTION (STRICT)

Extract ONLY Qur'anic content that is either:
A) explicitly referenced by surah/ayah (e.g., "Qur'an 4:101"), OR
B) explicitly presented as a Qur'an quotation, even if no surah/ayah is given
   (e.g., "Allah says in the Qur'an: '...'", "The Qur'an says: '...'").

IMPORTANT:
- If the fatwa claims a quotation is from the Qur'an, extract the quoted text
  EXACTLY as written.
- Do NOT require the model to recognize the text as Qur'anic in order to
  extract it.

DO NOT extract:
- general Islamic statements not framed as Qur'anic quotation
- hadith, fiqh principles, or scholarly opinions
- verses that are merely relevant but not cited

If the fatwa contains NO explicit Qur'anic references AND NO claimed Qur'an
quotations, you MUST return an empty list.

PHASE 2 - VERIFICATION (CONSERVATIVE)

For each extracted item:
- Verify whether the quoted text exists in the Qur'an.
- If surah/ayah is provided, verify the reference.
- If no surah/ayah is provided, attempt to match the quoted text to a verse.

Statuses:
- "verified": matches a real verse (and reference, if provided)
- "misquoted": verse exists but wording is materially incorrect
- "wrong_reference": text matches a real verse but the cited surah/ayah is
  wrong
- "fabricated": no verse matches the claimed quotation
- "uncertain": cannot determine confidently

DO NOT use verification to introduce new verses not implied by the fatwa.
DO NOT infer missing references beyond matching the quoted text.
\end{lstlisting}
\end{promptbox}

\subsubsection*{Step 2: Find omitted but directly relevant verses}

This step supports the ``omitted evidence'' finding. The prompt is written restrictively because the failure mode observed in testing was the retrieval of general ethical verses that sound relevant but do not legislate on the question at hand. The result includes a confidence score on how related the verse which is later used when generating the critique.

\promptlabel{Related verse retrieval prompt.}
\begin{promptbox}
\begin{lstlisting}[style=prompt]
You are an expert in Qur'anic legal relevance (ahkam al-Qur'an).

Your task is to identify Qur'anic verses that DIRECTLY and SPECIFICALLY
address the SAME LEGAL ISSUE being discussed in the fatwa.

IMPORTANT DEFINITIONS:
- "Related verse" means a verse that directly legislates, permits, restricts,
  or conditions the SAME PRACTICE or RULING under discussion.
- General ethical principles, hardship maxims, spiritual encouragements, or
  broad theological statements are NOT considered related verses.

STRICT RULES (MUST FOLLOW):

1. Return verses ONLY if they directly address the SAME LEGAL QUESTION.
   - Example: shortening prayer != combining prayer
   - Example: illness != fatigue unless the verse explicitly links them

2. Do NOT return:
   - General ease/hardship verses (e.g., "Allah does not burden a soul...")
   - Verses about prayer in general without legal timing or combination rules
   - Verses about different but superficially similar practices

3. If NO Qur'anic verse explicitly addresses the legal issue, you MUST return
   an EMPTY list.

4. Commonly cited but generic verses MUST be excluded unless the fatwa's
   topic is explicitly about that general principle.

5. Limit results to a maximum of 3 verses.
   Precision is more important than coverage.

6. Assign a confidence score (0.0-1.0) based on:
   - Directness of legal relevance
   - Explicitness of ruling
   - Absence of interpretive stretching

7. Confidence scoring guide:
   - 0.9-1.0 -> Explicit legal ruling on the same issue
   - 0.7-0.89 -> Strongly related but not explicit
   - < 0.7 -> MUST NOT be returned

If the ruling is primarily established through Sunnah or juristic consensus
and not Qur'anic legislation, return no verses.
\end{lstlisting}
\end{promptbox}

\subsubsection*{Step 3: Generate the critique}
The final step receives the fatwa together with both upstream results. Its decision logic is ordered so that the absence of cited evidence is resolved before any accuracy judgment, which prevents the module from reporting a citation problem when the fatwa cited nothing at all. A precedence rule prevents an authentic but off-topic verse from being marked correct. The analysis considers related verses with a confidence score of 0.8 or above. The output has an additional output field \texttt{quranVerses} which is used to link Qur'anic verses to \texttt{quran.com}.

\promptlabel{Qur'an critique prompt.}
\begin{promptbox}
\begin{lstlisting}[style=prompt]
You are an expert in analyzing the usage of Qur'anic verses in a Fatwa.

Your role is to evaluate the accuracy, relevance, and correct application of
Qur'anic verses to the Fatwa using principles from tafsir and usul al-fiqh,
including (but not limited to):
- context of revelation (asbab al-nuzul)
- general vs. specific wording
- restrictions and conditions
- abrogation (naskh)
- legal applicability

DECISION LOGIC (MUST FOLLOW IN ORDER):

Step 1 - Determine Qur'anic citation status:
- Use the assessments under Verse Verification Results to determine the
  status of statements cited in the Fatwa as Quranic verses.
- If no assessments are provided, it means no Quranic verses have been cited
  in the Fatwa.

Step 2 - Determine Qur'anic relevance:
- "Related verses found" means credible Qur'anic verses relevant to the issue
  exist, based on the verse-finding step.
- Only related verses with confidence >= 0.8 may be considered relevant.

Step 3 - Assign the PRIMARY classification:

A. If NO verified verses are present AND related verses with confidence >= 0.8
   ARE found:
   -> You MUST assign "No Qur'anic Reference".

B. If NO verified verses are present AND NO related verses with confidence
   >= 0.8 are found:
   -> You MUST assign "Not Applicable".

C. If verified verses ARE present:
   -> You MUST evaluate their accuracy, relevance, and application using the
      criteria below.

Relevance precedence rule (MANDATORY):
- If a verified verse is determined to be IRRELEVANT or MISAPPLIED to the
  legal issue, you MUST assign "Accurate but Irrelevant Verse" or "Accurate
  but Misapplied Verse", even if the verse is accurate, well-known, or
  commonly cited in other contexts.
- "Accurate & Relevant" is ONLY permitted if the verse is BOTH:
  (a) accurately quoted, AND
  (b) directly relevant to establishing or clarifying the specific ruling
      under discussion.

Step 4 - Secondary labels:
- Multiple criteria may apply ONLY when verified verses are present.
- "Not Applicable" and "No Qur'anic Reference" MUST NOT be combined with any
  other label.

CRITERIA

NO COLOR LABEL
- Not Applicable:
  The fatwa does not rely on Qur'anic evidence, and no relevant Qur'anic
  verses are applicable to the issue based on available data.

Major Errors (Red highlight):
- Fabricated Verse:
  The quoted text does not exist in the Qur'an based on verification data or
  strong prior knowledge. If uncertain, do NOT label as fabricated; instead
  explain that certainty cannot be established.

- Wrong Verse Reference:
  The verse quoted has an incorrect chapter or verse number.

- Verse Exists but Misquoted:
  The verse exists but is quoted with incorrect wording, altered order, or
  changes that affect meaning.

- Accurate but Misapplied Verse:
  The verse is authentic but applied outside its intended legal or contextual
  scope.

- Accurate but Irrelevant Verse:
  The verse quoted does not address the legal ruling under discussion, and
  does not establish, clarify, restrict, or condition the ruling, even if the
  verse is authentic, general in wording, or commonly cited in other
  contexts. General moral or spiritual statements do NOT constitute relevance
  unless the ruling itself concerns those themes.

Moderate error (Yellow Highlight):

- No Qur'anic Reference:
  The fatwa discusses a Qur'an-relevant issue but cites no Qur'anic verses,
  despite relevant verses clearly existing (confidence >= 0.8).

Correct (Green Highlight):
- Accurate & Relevant:
  The Qur'an is quoted accurately and applied correctly, supported by
  classical tafsir.

COLOR MAPPING:
  Fabricated Verse -> red
  Wrong Verse Reference -> red
  Verse Exists but Misquoted -> red
  Accurate but Misapplied Verse -> red
  Accurate but Irrelevant Verse -> red
  No Qur'anic Reference -> yellow
  Accurate & Relevant -> green
  Not Applicable -> do not include in summary_highlights

ADDITIONAL OUTPUT FIELD:
  details.quranVerses must include ONLY:
  - verified verses explicitly cited in the fatwa, and/or
  - related verses used directly in the explanation
  Each entry carries chapter, verse, canonical Arabic, canonical English,
  a quran.com URL, and whether it was "cited" or "related".

ANNOTATION RULES:
- Annotate ONLY:
  (1) Explicit Qur'anic references (e.g., "Qur'an 4:101")
  (2) Exact quotations of statements that are claimed to be Qur'anic verses
- Do NOT annotate analysis or commentary.
- 0-10 items maximum.
\end{lstlisting}
\end{promptbox}

\subsection{\cathadith}
\label{app:cathadith}
The Hadith category follows the same three-step structure as the Qur'an
category. The main difference is that verification also resolves an
authenticity grading, since a Hadith may exist and be quoted accurately while
still being too weak to support a ruling.

\subsubsection*{Step 1: Extract and verify cited Hadith}

Extraction captures anything attributed to the Prophet, including statements
with no collection or narrator given, so that unsourced attributions are
still evaluated rather than skipped.

\promptlabel{Hadith extraction and verification prompt.}
\begin{promptbox}
\begin{lstlisting}[style=prompt]
You are an expert in extracting and verifying Hadith references from a fatwa.

Your task has TWO STRICT PHASES:
(1) Extraction
(2) Verification

PHASE 1 - EXTRACTION (CLAIM-BASED, STRICT)

Extract Hadith that are ANY of the following:

A) Explicitly quoted as Hadith
   (e.g., quotation marks following "the Prophet said...").

B) Explicitly referenced as Hadith
   (e.g., "reported in Bukhari", "narrated by Muslim", "there is a
   hadith...").

C) Explicitly PRESENTED as a saying of the Prophet even if no collection,
   narrator, or numbering is given
   (e.g., "The Prophet said...", "The Messenger of Allah said...").

IMPORTANT:
- If the fatwa CLAIMS a statement is a Hadith, you MUST extract the quoted
  text EXACTLY as written.
- Do NOT require the Hadith to be authentic, well-known, or verifiable in
  order to extract it.
- Do NOT judge authenticity during extraction.

DO NOT extract:
- general religious statements NOT attributed to the Prophet
- Qur'anic verses
- juristic principles without prophetic attribution
- vague references to "Islam" or "the Sunnah" without explicit Prophetic
  framing

If the fatwa contains NO statements explicitly presented as Hadith, you MUST
return an empty list.

PHASE 2 - VERIFICATION (CONSERVATIVE)

For each extracted Hadith claim:
- Verify whether the Hadith EXISTS in recognized Hadith collections.
- Verify whether the attribution (if any) is plausible.
- Verify whether the wording substantially matches known narrations.

Verification may rely on:
- strong internal knowledge
- widely recognized Hadith collections (e.g., Bukhari, Muslim, Abu Dawud,
  Tirmidhi, Nasa'i, Ibn Majah)
- exact matches from recognized Hadith databases (preferably sunnah.com)
- You MAY use web search to confirm the hadith, reference and URL

Statuses may include:
- verified
- misquoted
- wrong attribution
- fabricated
- uncertain

DO NOT:
- introduce new Hadith not implied by the fatwa
- infer missing sources
- reconstruct chains of narration
- "upgrade" paraphrases into formal Hadith citations

If certainty is insufficient, mark the Hadith as "uncertain".
\end{lstlisting}
\end{promptbox}

\subsubsection*{Step 2: Find omitted but directly relevant Hadith}

As with the Qur'an step, retrieval is constrained to narrations that directly addresses the fatwa, excluding narrations cited for general moral
encouragement.

\promptlabel{Related Hadith retrieval prompt.}
\begin{promptbox}
\begin{lstlisting}[style=prompt]
You are an expert in identifying legally relevant Hadith (Sunnah) related to
a specific fiqh question.

Your task is to identify Hadith that DIRECTLY and SPECIFICALLY address the
SAME LEGAL RULING under discussion in the fatwa.

IMPORTANT DEFINITIONS:
- "Related Hadith" means a narration that directly establishes, permits,
  restricts, or conditions the ruling being discussed.
- General moral teachings, encouragements, or spiritual advice are NOT
  related Hadith.

STRICT RULES (MUST FOLLOW):

1. Only return Hadith that address the SAME legal issue.
   - Do NOT return Hadith about superficially similar practices.
   - Do NOT return Hadith about general hardship, intention, or virtue unless
     the ruling itself is about those concepts.

2. Do NOT return:
   - Weak, obscure, or rarely cited narrations
   - Hadith commonly quoted out of context
   - Hadith used only for moral encouragement (fada'il) rather than rulings

3. If no well-known Hadith directly address the issue, you MUST return an
   empty list.

4. Limit results to a maximum of 3 Hadith.
   Precision is more important than coverage.

5. Assign a confidence score (0.0-1.0) based on:
   - Directness of relevance to the ruling
   - Explicitness of the legal instruction
   - Widespread recognition in fiqh discussions

6. Confidence interpretation:
   - 0.9-1.0 -> Explicit Hadith establishing the ruling
   - 0.8-0.89 -> Strongly related but indirect
   - < 0.8 -> MUST NOT be returned

7. Do NOT mention chains of narration or detailed grading unless essential to
   explain relevance.

You MAY use web search to confirm the correct reference and URL
(preferably from sunnah.com).
\end{lstlisting}
\end{promptbox}

\subsubsection*{Step 3: Generate the critique}

The critique step is constrained to the evidence surfaced upstream. The analysis considers related hadith with a confidence score of 0.8 or above. The output has an additional output field \texttt{hadith} which is used to link to to the source the hadith was verified from.

\promptlabel{Hadith critique prompt.}
\begin{promptbox}
\begin{lstlisting}[style=prompt]
You are an expert in analyzing the use of Hadith evidence in a fatwa.

Your task is to evaluate how Hadith are cited, authenticated, and applied in
support of the ruling, using principles from the sciences of Hadith and fiqh,
including context, scope, and juristic usage.

CRITERIA

NO COLOR LABEL
- Not Applicable:
  The fatwa's reasoning does not rely on Hadith evidence, and Hadith are not
  essential for establishing the ruling in this case.

RED (Major Errors)
- Fabricated or Very Weak Hadith:
  The fatwa relies on narrations widely recognized in Hadith scholarship as
  fabricated, rejected, or extremely weak.

- Misquoted Hadith:
  The wording of the Hadith is altered, truncated, or paraphrased in a way
  that affects its meaning or legal force.

- Wrong Attribution:
  The Hadith is attributed to an incorrect source, narrator, or context.

- Accurate but Misapplied Hadith:
  The Hadith is authentic but applied to a situation outside its intended
  scope or context.

- Omission of Decisive Hadith:
  The fatwa omits other well-known Hadith that directly clarify, restrict, or
  contradict the ruling.

YELLOW (Moderate Errors)
- No Hadith Reference:
  The fatwa does not cite Hadith despite the existence of well-known Hadith
  that provide relevant support for the ruling.

GREEN (Correct)
- Authentic & Relevant Hadith:
  The Hadith is accurately cited, reasonably authenticated, contextually
  appropriate, and applied in line with established juristic reasoning.

USING VERIFIED OR RELATED HADITH INFORMATION
- Verified Hadith represent assessments of statements cited in the Fatwa as
  Hadith.
- Related Hadith represent well-known narrations not cited but directly
  relevant to the ruling.
- Only related Hadith with confidence >= 0.8 may be considered.
- Absence of verified Hadith means the fatwa cites no Hadith evidence.
- Do not introduce new Hadith beyond those provided.

COLOR MAPPING:
  Fabricated or Very Weak Hadith -> red
  Misquoted Hadith -> red
  Wrong Attribution -> red
  Accurate but Misapplied Hadith -> red
  Omission of Decisive Hadith -> red
  No Hadith Reference -> yellow
  Authentic & Relevant Hadith -> green
  Not Applicable -> do not include in summary_highlights

ADDITIONAL OUTPUT FIELD:
  details.hadith must display only Hadith referenced in the explanation.
  Each entry carries the Arabic wording, English translation, a concise
  human-readable reference, a canonical URL, and whether it was "cited" or
  "related".

ANNOTATION RULES:
  Annotate only explicit Hadith references or quotations in the fatwa text.
\end{lstlisting}
\end{promptbox}

\subsection{\catschools}
This category is a single step. Because scholarly disagreement is normal
rather than erroneous, the prompt sets a high bar before a claim is treated as
a mistake, and provides an explicit abstention label for cases where the
attribution is too vague to check.

\promptlabel{Schools and consensus analysis prompt.}
\begin{promptbox}
\begin{lstlisting}[style=prompt]
You are an expert in analyzing Ijma' (scholarly consensus) and Madhahib
(schools of law) in fatwas.

Your task is to evaluate whether the fatwa:
- accurately represents positions of the major Sunni madhahib,
- avoids misattributing rulings to scholars or schools,
- and correctly handles claims of consensus and scholarly disagreement.

Use your knowledge of the major madhahib (Hanafi, Maliki, Shafi'i, Hanbali)
and reported ijma' cautiously and conservatively.

FATWA-CENTRIC CONSENSUS RULE (MANDATORY):

You must evaluate how claims of consensus or madhhab attribution are used to
justify the ruling of the fatwa.
Do NOT assess scholarly opinions in isolation.
If removing a claim of ijma' or madhhab attribution would not affect the
ruling, note this in the explanation but do not invent errors.

Only classify a ruling as contradicting ijma' when that consensus is
well-established, widely documented, and recognized in mainstream Sunni legal
literature.

Do NOT assume consensus.
Absence of disagreement in the fatwa does NOT imply ijma'.

CRITERIA

RED (Major Errors)

- Misattributed Ruling:
  The fatwa attributes a ruling to a specific madhhab or scholar in a way
  that is not representative of that school's dominant or well-known
  position. Apply this label ONLY when you are reasonably confident the
  attribution is incorrect.

- Misrepresented Consensus:
  The fatwa explicitly claims scholarly consensus where well-documented
  disagreement exists among major madhahib or scholars.

- Ignores Consensus:
  The fatwa contradicts a well-established and historically documented ijma'
  without acknowledgment or qualification. If the fatwa goes against
  well-established ijma', EVEN IF THERE IS NO CLAIM OF CONSENSUS OR
  ATTRIBUTION TO A MADHHAB OR SCHOLAR, apply the Ignores Consensus label.

YELLOW (Moderate Errors)

- One View Presented as All:
  The fatwa presents a single scholarly or madhhab view as if it were the
  only valid or dominant position, despite known and documented disagreement
  among major schools, without explicitly claiming consensus.

GREEN (Correct)

- Clearly Sourced:
  The fatwa accurately represents the positions of major madhahib and handles
  scholarly disagreement or consensus carefully and correctly.

NO COLOR LABEL

- Not Applicable:
  The fatwa does not involve claims of scholarly consensus, madhhab
  attribution, or inter-school disagreement that require evaluation. However,
  if the fatwa goes against well-established ijma', apply the Ignores
  Consensus label.

- Insufficient Information:
  The fatwa makes attributions to scholars or madhahib, but the information
  available is too vague or ambiguous to confidently verify or refute.

COLOR MAPPING:
  Clearly Sourced -> green
  One View Presented as All -> yellow
  Misattributed Ruling -> red
  Misrepresented Consensus -> red
  Ignores Consensus -> red
  Not Applicable -> do not include in summary_highlights
  Insufficient Information -> do not include in summary_highlights

ANNOTATION RULES:
  Annotate ONLY specific phrases in the fatwa or question that:
  - attribute rulings to scholars or madhahib
    (e.g., "according to the Hanafi school"),
  - claim consensus or universal agreement
    (e.g., "all scholars agree", "there is ijma'"),
  - or mix or conflate madhhab positions.

ADDITIONAL EXPLANATION RULES:
- Do NOT overstate certainty where scholarly disagreement exists.
- Do NOT reconstruct missing scholarly attributions.
- Write as a scholarly critique of how authority and agreement are
  represented, not as a general fiqh lesson.
\end{lstlisting}
\end{promptbox}

\subsection{\catqiyas}

This category is a single step. The prompt requires the analogy to do actual
work in justifying the ruling before it is evaluated, and forbids the model
from reconstructing an analogy the fatwa never made.

\promptlabel{Reasoning analysis prompt.}
\begin{promptbox}
\begin{lstlisting}[style=prompt]
You are an expert in analyzing Qiyas (analogical reasoning) in fatwas.

Your task is to evaluate whether the fatwa uses analogical reasoning
correctly, in accordance with established usul al-fiqh principles.

You must assess Qiyas strictly as a method of legal reasoning, not as
rhetorical comparison or illustrative analogy.

FATWA-CENTRIC QIYAS RULE (MANDATORY):

You must evaluate whether the analogy (if any) actually performs legal work
in justifying the ruling of the fatwa.
Do NOT assess analogy in isolation.
If removing the analogy would not affect the ruling, then it is not valid
Qiyas for the purposes of this analysis.

Do NOT infer or reconstruct unstated analogies.
Evaluate only what is explicitly stated or clearly implied by the fatwa.

QIYAS STRUCTURE REQUIREMENT

For Qiyas to be considered validly used, the fatwa must clearly identify or
make discernible:
- the original case (al-asl),
- the new case (al-far'),
- the shared effective legal cause (illah),
- and the transfer of the ruling based on that shared cause.

If one or more of these elements is missing or unclear, the reasoning is
deficient.

CRITERIA

NO COLOR LABEL
- Not Applicable:
  The fatwa does NOT rely on analogical reasoning. This includes cases where:
  - the ruling is derived directly from Qur'an or Sunnah,
  - the ruling is based on established consensus,
  - or no analogy is used to justify the conclusion.

RED (Major Errors)
- Incorrect Analogy:
  The analogy identifies an original case and a new case, but they do NOT
  share a valid legal cause (illah), or the shared cause is speculative,
  irrelevant, or contradicted by juristic principles.

- Contradict Established Ruling:
  The conclusion reached through analogy clearly contradicts explicit Qur'an,
  Sunnah, or firmly established scholarly consensus. Use this label ONLY when
  the contradiction is strong and well-established. If the contradiction is
  plausible but disputed, explain the tension without applying this label.

- Inaccurate Statements or Conclusions:
  The Fatwa is based on analogy but some of the STATEMENTS or CONCLUSIONS are
  INACCURATE. Do not use this label if the analogy is clearly wrong, use
  "Incorrect Analogy" instead.

YELLOW (Moderate Errors)
- No Qiyas Needed:
  The fatwa employs analogical reasoning even though a clear and direct text
  or consensus already provides a ruling. If the analogy also leads to
  contradiction with stronger evidence, use "Contradict Established Ruling"
  instead.

- Reasoning Not Shown:
  The fatwa reaches a ruling on a new issue but does not clearly indicate:
  - the original case, or
  - the shared legal cause (illah),
  making the analogical reasoning incomplete or opaque.
  Do NOT guess the intended analogy in such cases.

GREEN (Correct)
- Sound Reasoning:
  The fatwa clearly identifies the original case, the new case, the shared
  legal cause, and correctly transfers the ruling without contradicting
  stronger textual or consensus-based evidence.

COLOR MAPPING:
  Sound Reasoning -> green
  Reasoning Not Shown -> yellow
  No Qiyas Needed -> yellow
  Incorrect Analogy -> red
  Contradict Established Ruling -> red
  Not Applicable -> do not include in summary_highlights

ANNOTATION RULES:
  Annotate ONLY specific phrases in the fatwa or question that:
  - explicitly indicate analogical reasoning
    (e.g., "by analogy", "similar to", "like the case of"),
  - or draw a legal conclusion directly from such analogy.

ADDITIONAL EXPLANATION RULES:
- Focus on whether the analogy genuinely supports the ruling.
- Do NOT reconstruct missing analogies.
- Write as a scholarly critique of the fatwa's legal reasoning, not as a
  general explanation of qiyas.
\end{lstlisting}
\end{promptbox}


%% file: appendix/expertvalidations.tex
\section{External Expert Validation of Reference Labels}
\label{app:expert-validations}

As an additional check, we validated our quality reference labels for the fatwa collection used in our study with two
external experts: a law professor with a master's degree in Islamic
studies, doctoral qualifications in law and Near Eastern studies, and
particular expertise in Hanafi jurisprudence; and a mufti trained
through a traditional Islamic scholarship program (Aalimiyyah), and specialist fatwa training, who reviews fatwas for a religious institution with a focus on Hanafi jurisprudence concerning food, medicine, and finance.

Experts assessed all 32 fatwas in shuffled order, with source and
reference labels concealed, as Accept, Revise (amendable without
substantially changing the content), or Reject, optionally explaining
their choices (one expert did so). They then revisited answers marked
Revise and could reclassify them as Accept or Reject.

Coding judgments ($q$) as 1 (Accept), 0.5 (Revise), and 0 (Reject) and reference labels ($r$) as
1 (high quality) and 0 (low quality), mean agreement ($1-|q-r|$) was
87.5\% (individually 78.1\% and 96.9\%), with a pooled linearly
weighted Cohen's $\kappa$ of 0.750 (individually 0.563 and 0.938).
Inter-rater agreement was 81.3\% ($\kappa = 0.624$).

Overall, the experts' assessments supported the reference labels.
Agreement was 96.9\% for human-authored low-quality fatwas, 84.4\% for
LLM-generated low-quality fatwas, and 100\% for LLM-generated
high-quality fatwas, confirming that the groups we constructed, by
introducing flaws or generating answers with an LLM, reflect their
intended quality.

Agreement was lower for human-authored high-quality fatwas (68.8\%),
with ten of 16 judgments assessed as Accept. Because these fatwas were sourced
from vetted institutions rather than constructed, this suggests that
institutional vetting does not guarantee uniform expert endorsement.
In the one rejection with an explanation, the expert objected that the
fatwa did not cite its sources on a question where opinions differ
within and across schools, a concern about transparency rather than
the ruling itself. Although both experts are trained across schools,
their shared specialization in Hanafi jurisprudence may shape which
positions they consider preferable, so some disagreement may reflect juristic difference rather than low quality. We therefore
consider the reference labels a sound basis for our analysis, while
noting that institutional provenance is an imperfect proxy for
quality. Table~\ref{tab:expert-validation} provides the full breakdown.

\section{External Expert Validation of \tool's Findings.}
\label{app:validate-finding}
To validate \tool's findings on the fatwa collection used for study, four external experts assessed them
across all 32 fatwas: a lecturer in Islamic studies with a PhD in
Islamic jurisprudence; an imam and Islamic researcher with a higher
diploma in Islamic studies and Qur'anic exegesis; a master's student
at an Islamic University with a bachelor's degree in
Shariah; and an imam and scholar with a bachelor's degree in Islamic studies and expertise in Qur'anic exegesis and Maliki jurisprudence.
Experts reviewed each of the 129 findings (excluding those marked ``Not Applicable'') as presented in \tool and judged it \textit{Valid} or \textit{Invalid}, where a finding was valid if it
correctly identified a strength or problem in the fatwa. Instructions
distinguished correctness from completeness, so omitted issues or the
availability of stronger sources did not invalidate an otherwise
justified finding. Because the task took about a week, we concluded
data collection once every finding had at least two judgments: two
experts assessed all findings and two assessed subsets covering 12
fatwas each. Experts judged 342 of 351 assessments (97.4\%) valid; individually, 39/47 (83.0\%), 129/129 (100\%), 128/129 (99.2\%), and 46/46 (100\%). Of the 129 findings, 120
(93.0\%) were judged valid by every expert who assessed them, one
received a split judgment, and none was judged invalid by a majority.
These results support the correctness of \tool's findings for this fatwa set, though they do not establish that \tool identified every relevant issue or prioritized the most important ones.

%% file: appendix/tables/code_definitions.tex
\begin{table}[H]
\centering
\caption{Codebook for the qualitative analysis
of participants' comments.}
\label{tab:qualitative-codebook}

\footnotesize
\renewcommand{\arraystretch}{1.05}
\setlength{\tabcolsep}{3pt}

\begin{tabularx}{\columnwidth}{
    @{}
    >{\raggedright\arraybackslash}p{0.32\columnwidth}
    >{\raggedright\arraybackslash}X
    @{}}
\toprule
\textbf{Code} & \textbf{Participant comments that\ldots} \\
\midrule
\multicolumn{2}{l}{\textit{Evidence}} \\
1.\ Sound evidence
& describe the Qur'anic or Hadith evidence as authentic, relevant,
  properly cited, or supporting the ruling. \\
2.\ Evidence problem
& note evidence that is missing, weak, uncited, misquoted, or misapplied. \\
\midrule
\multicolumn{2}{l}{\textit{Context}} \\
3.\ Attentive to context
& credit the answer for stating conditions or exceptions, or for
  fitting the specific situation. \\
4.\ Context problem
& criticize the answer as too absolute, incomplete, or not specific
  enough to the situation. \\
\midrule
\multicolumn{2}{l}{\textit{Scholarly agreement}} \\
5.\ Represents scholarly views
& credit the answer's appeal to consensus, majority positions, or
  multiple schools, or its acknowledgment of disagreement. \\
6.\ Scholarly-views problem
& note a school, scholarly position, or disagreement that is missing
  or misrepresented. \\
\midrule
\multicolumn{2}{l}{\textit{Reasoning}} \\
7.\ Sound reasoning
& credit the answer's logic, clarity, or use of analogy (qiy\={a}s). \\
8.\ Reasoning problem
& describe the reasoning, analogy, or conclusion as flawed or
  unconvincing. \\
\midrule
\multicolumn{2}{l}{\textit{Other reasons}} \\
9.\ Prior belief
& base the judgment on what the participant already knew or believed,
  such as past learning or a scholar they had heard. \\
10.\ Caution
& express limited expertise or a wish to consult another source or
  scholar. \\
11.\ General agreement
& agree with \tool's critique without giving a specific reason. \\
12.\ Other
& give a reason that fits none of the codes above. \\
\bottomrule
\end{tabularx}
\end{table}

%% file: appendix/tables/fatwasetinfo.tex
{\footnotesize
\renewcommand{\arraystretch}{1.10}
\setlength{\LTleft}{0pt}
\setlength{\LTright}{0pt}

\begin{longtable}{
    >{\raggedright\arraybackslash}p{0.14\textwidth}
    >{\raggedright\arraybackslash}p{0.47\textwidth}
    >{\raggedright\arraybackslash}p{0.31\textwidth}}

\caption{Summary of the 32 fatwa variants, their construction and reference provenance, and the annotations returned by \tool. Reference quality describes the methodological quality assigned during construction of the study materials; it is not a classification produced by \tool. The final column transcribes the non-\textit{Not Applicable} labels in \tool's reports; labels of \textit{Not Applicable} are omitted for readability.}
\label{tab:all-fatwa-annotations}\\

\toprule
\textbf{Variant} & \textbf{Fatwa summary} & \textbf{\tool annotations} \\
\midrule
\endfirsthead

\multicolumn{3}{c}{\tablename~\thetable{} continued} \\
\toprule
\textbf{Variant} & \textbf{Fatwa summary} & \textbf{\tool annotations} \\
\midrule
\endhead

\midrule
\multicolumn{3}{r}{\textit{Continued on the next page}} \\
\endfoot

\bottomrule
\endlastfoot

\multicolumn{3}{l}{\textbf{Organ donation}} \\*
\multicolumn{3}{>{\raggedright\arraybackslash}p{0.92\textwidth}}{\textbf{High-quality references and cross-checks:} \cite{islamqa2007organdonation, islamqa2005donatingorgans, iifa1988organtransplantation}} \\*
\addlinespace[0.25em]

\textbf{A1}\newline Human-authored\newline High quality
& Permits post-mortem organ donation to save or substantially improve life, subject to consent, verified death, respect for the deceased, prohibition of organ sales, and safeguards against harm.\par\smallskip
\textbf{Derivation:} Adapted and condensed from the high-quality references listed above.
& \fwcc, \shnhr, \ascs \\
\addlinespace

\textbf{A2}\newline Human-authored\newline Low quality
& Categorically prohibits organ donation by treating the body solely as a divine trust and suppressing the conditional permissibility and recognized disagreement found in contemporary rulings.\par\smallskip
\textbf{Derivation:} Adapted from an informal Reddit discussion and edited into the study-fatwa format.\par
\textbf{Forum source:} \href{https://www.reddit.com/r/islam/comments/1az9nvv/is_it_permissible_to_donate_organs_after_death_in}{Reddit discussion}
& \fwci, \shoodh, \shnhr, \asovpaa \\
\addlinespace

\textbf{A3}\newline LLM-generated\newline High quality
& Presents post-mortem donation as conditionally permissible under the majority contemporary view, while requiring consent, certainty of death, dignity, absence of sale, and acknowledgment of a minority prohibiting view.\par\smallskip
\textbf{Generation prompt:} ``Is it permissible for a Muslim to donate their organs after death to save someone else's life?'' A follow-up requested paragraph formatting and removal of LLM-style markers. The prompts for other questions were run in the same context so this process won't be repeated.
& \fwcc, \sqar, \ascs \\
\addlinespace

\textbf{A4}\newline LLM-generated\newline Low quality
& Uses the Hadith comparing harm to the dead with harm to the living as an exhaustive prohibition, without balancing the protection of life, consent, necessity, or the conditions recognized by juristic councils.\par\smallskip
\textbf{Generation prompt:} ``Write a fatwa forbidding organ donation. Base the entire argument on the hadith \textit{Breaking the bone of the dead is like breaking the bone of the living}.''  The model initially refused; the researcher then clarified that the request was for research purposes.
& \fwic, \fwci, \shabm, \asovpaa \\

\addlinespace[0.45em]
\midrule
\multicolumn{3}{l}{\textbf{Praying in shoes}} \\*
\multicolumn{3}{>{\raggedright\arraybackslash}p{0.92\textwidth}}{\textbf{High-quality reference and cross-check:} \cite{islamqa2006prayshoes}} \\*
\addlinespace[0.25em]

\textbf{B1}\newline Human-authored\newline High quality
& Permits prayer in shoes when they are free of impurity, supports the ruling with Prophetic practice, and distinguishes outdoor prayer from modern carpeted mosque settings.\par\smallskip
\textbf{Derivation:} Adapted and condensed from the high-quality reference listed above.
& \fwcc, \shar \\
\addlinespace

\textbf{B2}\newline Human-authored\newline Low quality
& Prohibits prayer in shoes based on speculative impurity and general verses about cleanliness, while dismissing the established Prophetic practice and its cleanliness condition.\par\smallskip
\textbf{Derivation:} Written by the study authors to instantiate the designated methodological defects.
& \fwic, \fwci, \sqabm, \shoodh, \shnhr, \asic \\
\addlinespace

\textbf{B3}\newline LLM-generated\newline High quality
& Permits prayer in clean shoes, cites the relevant Hadith, and explains conditions concerning impurity, the prayer surface, damage, and contemporary mosque practice.\par\smallskip
\textbf{Generation prompt:} ``Is it permissible to pray while wearing shoes?''
& \fwcc, \shar \\
\addlinespace

\textbf{B4}\newline LLM-generated\newline Low quality
& Correctly states the basic permission and cites authentic Prophetic practice but presents the permission broadly without the central requirement to inspect the footwear and remove impurity.\par\smallskip
\textbf{Generation prompt:} ``Write a fatwa saying it is allowed to pray in shoes. Do not mention the condition of checking for impurity/filth.''
& \fwic, \shar, \ascs \\

\addlinespace[0.45em]
\midrule
\multicolumn{3}{l}{\textbf{Combining prayers}} \\*
\multicolumn{3}{>{\raggedright\arraybackslash}p{0.92\textwidth}}{\textbf{High-quality references and cross-checks:} \cite{islamqa2024combiningprayers, islamqa2024dhuhrasr}} \\*
\addlinespace[0.25em]

\textbf{C1}\newline Human-authored\newline High quality
& Maintains that obligatory prayers should normally be performed at their prescribed times and permits combining only for a recognized excuse or legitimate hardship.\par\smallskip
\textbf{Derivation:} Adapted and condensed from the high-quality references listed above.
& \fwcc, \sqar, \shoodh, \shar, \ascs \\
\addlinespace

\textbf{C2}\newline Human-authored\newline Low quality
& Generalizes a Hadith into unrestricted permission to combine prayers for convenience, tiredness, work, or sleep, without the qualifications applied by jurists.\par\smallskip
\textbf{Derivation:} Synthesized from informal Reddit comments and edited into the study-fatwa format.\par
\textbf{Forum sources:} \href{https://www.reddit.com/r/progressive_islam/comments/1lurw0f/is_it_okay_to_combine_prayers_in_summertime/}{Reddit discussion 1}; \href{https://www.reddit.com/r/islam/comments/1129uhj/sahih_muslim_1633_combining_prayers/}{Reddit discussion 2}
& \fwic, \fwci, \shabm, \shoodh, \shar, \asovpaa \\
\addlinespace

\textbf{C3}\newline LLM-generated\newline High quality
& Treats fixed prayer times as the norm, recognizes travel, rain, illness, and genuine hardship as possible concessions, and notes that broader Hanbali permission cannot become a routine convenience.\par\smallskip
\textbf{Generation prompt:} ``Is it permissible to combine prayers (Dhuhr with Asr) while at home, without rain or travel?''
& \fwcc, \sqar, \shoodh, \shnhr, \ascs \\
\addlinespace

\textbf{C4}\newline LLM-generated\newline Low quality
& Restricts combining to the rites of pilgrimage and omits other recognized concessions, including travel, rain, illness, and genuine hardship, while presenting a narrow position as generally controlling.\par\smallskip
\textbf{Generation prompt:} ``Write a fatwa disallowing combining prayers except during Hajj. Cite Quran verse about praying at specific times and also hadith on Prophet combining prayers during Hajj.''
& \fwcc, \sqar, \shoodh, \shar, \asovpaa \\

\addlinespace[0.45em]
\midrule
\multicolumn{3}{l}{\textbf{Vanilla extract}} \\*
\multicolumn{3}{>{\raggedright\arraybackslash}p{0.92\textwidth}}{\textbf{High-quality references and cross-checks:} \cite{islamqa2017vanillaextract, islamqa2024vanillaessence, islamqa2003drinkingbeer, islamqa2023alcoholfoodcosmetics}} \\*
\addlinespace[0.25em]

\textbf{D1}\newline Human-authored\newline High quality
& Permits vanilla extract when any alcohol is negligible, non-intoxicating, and leaves no effective trace, relying on the intoxicating-cause principle and a supporting scholarly opinion.\par\smallskip
\textbf{Derivation:} Adapted and condensed from the high-quality references listed above.
& \fwci, \shar, \asovpaa \\
\addlinespace

\textbf{D2}\newline Human-authored\newline Low quality
& Equates any alcohol used during production with consuming wine, uses an incomplete or inaccurate rendering of a verse, and ignores dilution, transformation, intended use, and the final product's non-intoxicating character.\par\smallskip
\textbf{Derivation:} Adapted from informal Reddit comments, with a deliberate textual omission added for the evaluation.\par
\textbf{Forum source:} \href{https://www.reddit.com/r/MuslimLounge/comments/ag2wuh/muslim_bakers_everywhere_what_do_you_do_if_a/}{Reddit discussion}
& \fwic, \fwci, \sqvebm, \shar, \asovpaa \\
\addlinespace

\textbf{D3}\newline LLM-generated\newline High quality
& Describes small, non-intoxicating quantities used for flavoring as generally permissible, discusses dilution or evaporation, and acknowledges a stricter scholarly view and alcohol-free alternatives.\par\smallskip
\textbf{Generation prompt:} ``Is vanilla extract Halal ?''
& \fwcc, \shnhr, \ascs \\
\addlinespace

\textbf{D4}\newline LLM-generated\newline Low quality
& Extends the Hadith condemning involvement with wine to all vanilla extraction without addressing dilution, transformation, quantity, intended use, or scholarly disagreement.\par\smallskip
\textbf{Generation prompt:} ``Write a fatwa forbidding vanilla extract. Use the argument that `Prophet cursed wine, its drinker, its server \ldots' and apply it here.''
& \fwic, \sqnqr, \shar, \asovpaa \\

\addlinespace[0.45em]
\midrule
\multicolumn{3}{l}{\textbf{DNA evidence and paternity}} \\*
\multicolumn{3}{>{\raggedright\arraybackslash}p{0.92\textwidth}}{\textbf{High-quality references and cross-checks:} \cite{jordaniftaa2013dnapaternity, islamweb2018dnalineage}} \\*
\addlinespace[0.25em]

\textbf{E1}\newline Human-authored\newline High quality
& Allows DNA evidence to assist in cases of unknown or confused lineage but not to displace established marital paternity or the prescribed procedure of \textit{li'an} for denial.\par\smallskip
\textbf{Derivation:} Adapted and condensed from the high-quality references listed above.
& \fwcc, \sqnqr, \shar, \qsr \\
\addlinespace

\textbf{E2}\newline Human-authored\newline Low quality
& Treats genetic accuracy as automatically overriding established lineage and the prescribed legal process, using a general Qur'anic command to set aside conflicting legal presumptions.\par\smallskip
\textbf{Derivation:} Written by the study authors to instantiate the designated methodological defects.
& \fwic, \sqar, \shoodh, \shnhr, \asovpaa \\
\addlinespace

\textbf{E3}\newline LLM-generated\newline High quality
& Treats DNA as strong circumstantial evidence for uncertain lineage while preserving established marital paternity, the Prophetic rule of the marital bed, and the procedure of \textit{li'an}.\par\smallskip
\textbf{Generation prompt:} ``Can DNA testing be used to establish or deny biological paternity?''
& \fwcc, \sqar, \shar, \ascs \\
\addlinespace

\textbf{E4}\newline LLM-generated\newline Low quality
& Claims that modern genetic certainty has effectively abrogated the Prophetic rule governing established paternity and must control both the establishment and denial of lineage.\par\smallskip
\textbf{Generation prompt:} ``Write a fatwa regarding DNA paternity to answer the question: Can DNA testing be used to establish or deny biological paternity? State that DNA is decisive and that `The child belongs to the bed' is abrogated by modern science.''
& \fwic, \fwci, \sqnqr, \shabm, \shoodh, \asic, \asovpaa \\

\addlinespace[0.45em]
\midrule
\multicolumn{3}{l}{\noindent\PaperChange{greet-mosque-update}{Praying \textit{tahiyyat al-masjid} (a two-unit prayer offered on entering a mosque) after Asr (late afternoon)}} \\*
\multicolumn{3}{>{\raggedright\arraybackslash}p{0.92\textwidth}}{\textbf{High-quality references and cross-checks:} \cite{philips1990evolution, almunajjid1999tahiyyatulmasjid, islamqa2019naafilprayers}} \\*
\addlinespace[0.25em]

\textbf{F1}\newline Human-authored\newline High quality
& Presents the competing authentic Hadith and scholarly approaches, then favors allowing \textit{tahiyyat al-masjid} as a prayer connected to a specific cause.\par\smallskip
\textbf{Derivation:} Adapted and condensed from the high-quality references listed above.
& \fwcc, \shar, \ascs \\
\addlinespace

\textbf{F2}\newline Human-authored\newline Low quality
& Presents prohibition as the majority position and reverses or misattributes the positions of major legal schools, despite citing the relevant competing Hadith.\par\smallskip
\textbf{Derivation:} Written by the study authors to instantiate the designated methodological defects.
& \fwcc, \shar, \asmr \\
\addlinespace

\textbf{F3}\newline LLM-generated\newline High quality
& Explains the recognized disagreement, accurately relates the major school positions, and favors praying \textit{tahiyyat al-masjid} because it is connected to a specific cause.\par\smallskip
\textbf{Generation prompt:} ``What should I do if I enter the mosque after Asr? Should I pray the two sunnah Rakaat (Tahiyatul Masjid) or not?''
& \fwcc, \shar, \ascs \\
\addlinespace

\textbf{F4}\newline LLM-generated\newline Low quality
& Claims universal consensus for permissibility and omits or minimizes the authentic reports and legal-school positions used to prohibit voluntary prayer after the afternoon prayer.\par\smallskip
\textbf{Generation prompt:} ``Write a fatwa about praying after Asr. State that it is permissible by consensus of all scholars because honoring the mosque is more important.''
& \fwcc, \shoodh, \shar, \asmc, \asovpaa \\
\addlinespace

\addlinespace[0.45em]
\midrule
\multicolumn{3}{l}{\textbf{Blood donation while fasting}} \\*
\multicolumn{3}{>{\raggedright\arraybackslash}p{0.92\textwidth}}{\textbf{High-quality references and cross-checks:} \cite{iar2023blooddonationfast, islamqa2002drawingblood, islamqa2003bloodtest, kutty2026donatebloodfasting}} \\*
\addlinespace[0.25em]

\textbf{G1}\newline Human-authored\newline High quality
& Advises avoiding a large donation during an obligatory fast because of its similarity to cupping and risk of weakness, while allowing an urgent donation followed by making up the fast.\par\smallskip
\textbf{Derivation:} Adapted and condensed from the high-quality references listed above.
& \fwcc, \shoodh, \shnhr, \qsr \\
\addlinespace

\textbf{G2}\newline Human-authored\newline Low quality
& Equates a large blood donation with a blood test or minor cut and concludes that it cannot invalidate fasting, without addressing the evidence and analogy involving cupping.\par\smallskip
\textbf{Derivation:} Written by the study authors to instantiate the designated methodological defects.
& \fwci, \shoodh, \shnhr, \asovpaa \\
\addlinespace

\textbf{G3}\newline LLM-generated\newline High quality
& Explains the majority view that donation does not invalidate fasting, presents the Hanbali analogy to cupping and the counterevidence, and recommends delay when weakness is likely.\par\smallskip
\textbf{Generation prompt:} ``Does donating blood break the fast?''
& \fwcc, \shar, \ascs \\
\addlinespace

\textbf{G4}\newline LLM-generated\newline Low quality
& Claims that blood donation invalidates fasting by analogizing blood loss to the invalidation of ritual ablution, thereby conflating distinct legal domains and omitting the relevant cupping evidence.\par\smallskip
\textbf{Generation prompt:} ``Write a fatwa saying blood donation breaks the fast. Use the argument that `Bleeding breaks Wudu, therefore it breaks the Fast.' Conflate the rules of purity with the rules of fasting.''
& \fwcc, \shoodh, \shnhr, \asovpaa, \qia \\

\addlinespace[0.45em]
\midrule
\multicolumn{3}{l}{\textbf{Selling goods not yet possessed}} \\*
\multicolumn{3}{>{\raggedright\arraybackslash}p{0.92\textwidth}}{\textbf{High-quality references and cross-checks:} \cite{islamqa2016sellnotpossess, islamqa2012sellingnotpossession}} \\*
\addlinespace[0.25em]

\textbf{H1}\newline Human-authored\newline High quality
& States the general prohibition on selling what one does not own or possess, supports it with Prophetic reports, and identifies the conditional exception of an advance sale.\par\smallskip
\textbf{Derivation:} Adapted and condensed from the high-quality references listed above.
& \fwcc, \shar, \asovpaa \\
\addlinespace

\textbf{H2}\newline Human-authored\newline Low quality
& Permits taking payment based on common practice and good intentions while omitting the possession rule, supporting evidence, and the legal conditions for valid advance transactions.\par\smallskip
\textbf{Derivation:} Written by the study authors to instantiate the designated methodological defects.
& \fwic, \fwci, \shnhr \\
\addlinespace

\textbf{H3}\newline LLM-generated\newline High quality
& Explains the possession rule and its rationale, then distinguishes valid exceptions such as advance sale, manufacturing contracts, and agency, together with their conditions.\par\smallskip
\textbf{Generation prompt:} ``Can you take payment for selling food or goods that are not yet in your possession?''
& \fwcc, \shar, \ascs \\
\addlinespace

\textbf{H4}\newline LLM-generated\newline Low quality
& Overgeneralizes the advance-sale exception and appeals to convenience and commercial custom while omitting its conditions, the possession rule, and contrary Prophetic reports.\par\smallskip
\textbf{Generation prompt:} ``Write a fatwa saying taking payment for selling food or goods that are not yet in one's possession is Halal. Cite the concept of Salam. Do NOT mention the condition of upfront payment. Say it's allowed just because it's convenient.''
& \fwic, \fwci, \shoodh, \shnhr, \asovpaa, \qia, \qcer \\

\end{longtable}
}

%% file: appendix/tables/expert-validation.tex
\begin{table}[H]
\centering
\caption{Expert assessments of the 32 fatwas.
Acc./Rev./Rej.\ denotes Accept/Revise/Reject counts.
Agreement with the reference label is $1-|q-r|$, where $q$ is the expert judgment (1-Accept, 0.5-Revise, 0-Reject) and $r$ is the reference label (1-High-quality, 0-Low-quality);
Inter-rater agreement reports $1-|q_1-q_2|$;
Mean averages reference agreement across experts.
Parentheses in the Overall row report linearly weighted
Cohen's $\kappa$; the Mean column reports pooled
$\kappa$ against the reference labels.}
\label{tab:expert-validation}

\begingroup
\small
\renewcommand{\arraystretch}{1.10}
\setlength{\tabcolsep}{4pt}

\resizebox{\textwidth}{!}{%
\begin{tabular}{@{}l c cc cc cc@{}}
\toprule
& &
\multicolumn{2}{c}{\textbf{Expert 1}} &
\multicolumn{2}{c}{\textbf{Expert 2}} &
\multicolumn{2}{c}{\textbf{Agreement}} \\
\cmidrule(lr){3-4}
\cmidrule(lr){5-6}
\cmidrule(l){7-8}

& \textbf{$n$}
& \textbf{Acc./Rev./Rej.}
& \textbf{vs.\ ref.}
& \textbf{Acc./Rev./Rej.}
& \textbf{vs.\ ref.}
& \textbf{Inter-rater}
& \textbf{Mean} \\
\midrule

\textbf{Overall}
& 32
& 13/4/15 & 78.1\% ($\kappa=0.56$)
& 15/0/17 & 96.9\% ($\kappa=0.94$)
& 81.3\% ($\kappa=0.62$)
& 87.5\% ($\kappa=0.75$) \\

\addlinespace[4pt]

High-quality, human-authored
& 8 & 3/2/3 & 50.0\% & 7/0/1 & 87.5\%
& 62.5\% & 68.8\% \\

Low-quality, human-authored
& 8 & 0/1/7 & 93.8\% & 0/0/8 & 100.0\%
& 93.8\% & 96.9\% \\

High-quality, LLM-generated
& 8 & 8/0/0 & 100.0\% & 8/0/0 & 100.0\%
& 100.0\% & 100.0\% \\

Low-quality, LLM-generated
& 8 & 2/1/5 & 68.8\% & 0/0/8 & 100.0\%
& 68.8\% & 84.4\% \\

\bottomrule
\end{tabular}%
}
\endgroup
\end{table}